\documentclass[a4paper,11pt]{article}
\usepackage[margin=2.5cm]{geometry}
\usepackage[T1]{fontenc}
\usepackage{lmodern,microtype,dsfont,mathrsfs}
\usepackage{amsmath,amssymb,amsfonts,mathtools,booktabs,array}
\usepackage{cite}
\usepackage[colorlinks=true,linkcolor=blue,citecolor=blue,urlcolor=blue]{hyperref}
\usepackage{authblk}

\numberwithin{equation}{section}
\newcommand{\En}[1]{E_{#1(#1)}}
\newcommand{\SO}[1]{\mathrm{SO}(#1)}
\newcommand{\SL}[1]{\mathrm{SL}(#1)}
\newcommand{\SU}[1]{\mathrm{SU}(#1)}
\newcommand{\USp}[1]{\mathrm{USp}(#1)}
\newcommand{\U}[1]{\mathrm{U}(#1)}
\newcommand{\cA}{\mathcal{A}}
\newcommand{\cB}{\mathcal{B}}
\newcommand{\cF}{\mathcal{F}}
\newcommand{\cG}{\mathcal{G}}
\newcommand{\cL}{\mathcal{L}}
\newcommand{\cM}{\mathcal{M}}
\newcommand{\cT}{\mathcal{T}}
\newcommand{\cU}{\mathcal{U}}
\newcommand{\cV}{\mathcal{V}}
\newcommand{\cY}{\mathcal{Y}}
\newcommand{\bbT}{\mathbb{T}}
\newcommand{\bbP}{\mathbb{P}}
\newcommand{\Tr}{\operatorname{Tr}}
\newcommand{\avg}[1]{\big\langle #1\big\rangle}
\newcommand{\mbf}[1]{\mathbf{#1}}
\newcommand{\obf}[1]{\overline{\mathbf{#1}}}
\newcommand{\nt}{\tilde n}
\newcommand{\uM}{{\underline{M}}}\newcommand{\uN}{{\underline{N}}}\newcommand{\uK}{{\underline{K}}}
\newcommand{\uL}{{\underline{L}}}\newcommand{\uQ}{{\underline{Q}}}\newcommand{\uR}{{\underline{R}}}

\title{Cubic couplings of Kaluza--Klein scalars on AdS$_5\times S^5$\\[0.3em] from Exceptional Field Theory}
\author[1]{Bastien Duboeuf\footnote{$\texttt{bastien.duboeuf@aei.mpg.de}$}}
\affil[1]{Max-Planck-Institut f\"ur Gravitationsphysik (Albert-Einstein-Institut), Am M\"uhlenberg 1, 14476 Potsdam, Germany}

\begin{document}

\date{}
\maketitle

\begin{abstract}
Exceptional Field Theory gives a compact formula for the cubic couplings of Kaluza--Klein scalars around the vacua of a maximal consistent truncation. We evaluate numerically the $\En6$ Exceptional Field Theory potential directly on the fluctuations, and use this evaluation to determine the scalar cubic formula around the vacua of $\SO6$ gauged supergravity, correcting the formula given in a previous paper. The formula does not use supersymmetry, and we have tested it, up to level four, around vacua with less or no supersymmetry. On AdS$_5\times S^5$ the formula reduces to integrals over the sphere of local expressions in the fields, with at most two derivatives. For the neutral scalars under SO(2), we obtain closed formulas at all Kaluza--Klein levels both by fitting the computed couplings and by deriving them from the cubic formula, together with a single expression that covers all neutral channels. For the charged scalars we fit closed formulas to couplings computed at levels up to six, and test them on couplings at levels seven and eight. On AdS$_5\times S^5$ superconformal symmetry fixes all these couplings in terms of the coupling of three chiral primaries; we reconstruct them from the three-point functions of half-BPS multiplets of $\mathcal N=4$ super Yang--Mills theory and find agreement in all channels, including normalisation.
\end{abstract}
\newpage
\tableofcontents
\newpage

\section{Introduction}\label{sec:intro}

In the AdS/CFT correspondence the fields of a supergravity compactification on AdS$_{d+1}\times M$ are dual to operators of a conformal field theory in $d$ dimensions. Masses of Kaluza--Klein (KK) fields give the conformal dimensions of the dual operators, and cubic couplings between KK fields give their three-point functions at strong coupling~\cite{Freedman:1998tz,Lee:1998bxa}. Computing these couplings directly in ten or eleven dimensions is difficult. One has to expand the higher-dimensional equations of motion to second order around the background, disentangle the fields, and perform field redefinitions that remove terms with derivatives~\cite{Lee:1998bxa,Arutyunov:1999en}. For AdS$_5\times S^5$, where the dual theory is $\mathcal N=4$ super Yang--Mills, this has been done only for a few towers of scalar fields~\cite{Lee:1998bxa,Arutyunov:1999en,Bastianelli:1999vm,Lee:1999pj,Arutyunov:2000py}, and similar results exist for AdS$_7\times S^4$ and AdS$_4\times S^7$~\cite{Corrado:1999pi,Bastianelli:1999en,Bastianelli:1999vm}.

On AdS$_5\times S^5$ all KK scalars belong to the half-BPS multiplets of $\mathcal N=4$ super Yang--Mills, whose superconformal primaries are the chiral primary operators. The three-point function of three such multiplets is fixed by superconformal symmetry up to one constant~\cite{Howe:1998zi,Eden:1999gh,Heslop:2001gp}. This constant is not renormalised: this was conjectured in~\cite{Lee:1998bxa}, checked at one loop in~\cite{DHoker:1998vkc}, and proven in~\cite{Baggio:2012rr}. The cubic couplings of all scalars at given levels are therefore determined by the coupling of the three chiral primaries.

These couplings can be obtained in several ways, two of which we use in the present paper: from superconformal symmetry, as in Section~\ref{sec:scft}, or from ExFT, as in Sections~\ref{sec:cubic} and~\ref{sec:s5}. They can also be derived from ten-dimensional supergravity~\cite{Lee:1998bxa,Arutyunov:1999en,Bastianelli:1999vm}. Methods that use superconformal symmetry instead of the supergravity Lagrangian have also given all tree-level four-point functions of chiral primaries, in Mellin space~\cite{Rastelli:2016nze,Rastelli:2017udc} or through a hidden ten-dimensional conformal symmetry~\cite{Caron-Huot:2018kta}. Yet, although they are fixed by symmetry, the cubic couplings of the scalar towers, in a basis of supergravity fields, have not been written down before, apart from a few towers~\cite{Lee:1998bxa,Arutyunov:1999en,Bastianelli:1999vm,Lee:1999pj,Arutyunov:2000py}; we give them all.

The main interest of this paper, however, lies in the method, for which AdS$_5\times S^5$ is a test case: there every coupling can be checked against symmetry, whereas around vacua with less or no supersymmetry the three-point functions are not fixed by symmetry and the couplings computed in supergravity are genuine predictions. The cubic formula determined in the paper, and the numerical evaluation on which it rests, do not use supersymmetry and apply to such vacua.

Exceptional Field Theory (ExFT)~\cite{Hohm:2013pua,Hohm:2013vpa} offers a way to compute these couplings directly in five dimensions. It rewrites ten- and eleven-dimensional supergravity in variables adapted to a compactification to five dimensions, where the hidden symmetry $\En6$ is manifest. When the compactification admits a consistent truncation to maximal gauged supergravity, as $S^5$ does~\cite{Hohm:2014qga,Lee:2014mla}, the KK fluctuations can be written as products of the five-dimensional fields of the truncation with scalar harmonics. This made it possible to compute the KK spectra of many vacua~\cite{Malek:2019eaz,Malek:2020yue,Varela:2020wty,Cesaro:2020soq}, and to find vacua whose truncation lies beyond the maximally symmetric vacuum~\cite{Duboeuf:2022mam,Duboeuf:2023dmq,Duboeuf:2024tbd,Blair:2024ofc,Rovere:2025jks}. In~\cite{Duboeuf:2023cth} the same idea was applied to couplings. That work showed that $n$-point couplings are controlled by integrals of $n$ scalar harmonics, and gave universal formulas for the cubic couplings around any vacuum of a five-dimensional consistent truncation.

In this paper we revisit the cubic couplings of scalar fields, for two reasons. First, the formula for these couplings in~\cite{Duboeuf:2023cth} was obtained from a long symbolic expansion, which is difficult to check by hand. Here we build an independent check: a direct numerical evaluation of the ExFT potential on the fluctuations. Comparing with it, we found that the formula of~\cite{Duboeuf:2023cth} is not correct around a general vacuum; on the round sphere it differs from ours by a single prefactor (Appendix~\ref{app:oldformula}). We then determined the correct formula by fitting a general ansatz to this evaluation, and tested it on many couplings that were not used in the fit. Second, we want explicit expressions for the couplings. On AdS$_5\times S^5$ we reduce the general formula to integrals over the sphere of simple expressions in the fields, and obtain closed formulas for the couplings of all scalar towers, at all KK levels.

Our main results are the following. We obtain the scalar cubic formula, Eq.~\eqref{eq:Gfull}, and check it against a direct numerical evaluation of the ExFT potential around four vacua of $\SO6$ gauged supergravity. The structure of the cubic formula does not refer to $S^5$, but in this work we use it only for the $\SO6$ truncation, around any vacuum of which we expect it to hold. On AdS$_5\times S^5$, we give closed formulas for the cubic couplings of all towers of scalar fields; they are collected in Table~\ref{tab:summary}. For the neutral towers under SO(2), their couplings were obtained in two ways: fitted to the computed couplings, as for the charged towers, and derived from Eq.~\eqref{eq:Gfull} at all levels. A single expression, Eq.~\eqref{eq:universal}, gives the coupling of any three neutral scalars, with coefficients that are polynomials in the levels. For the charged towers the formulas are fitted to couplings computed with KK levels $\leq 6$ and tested, without refit, on couplings at levels $7$ and $8$; Eqs.~\eqref{eq:univhff} and~\eqref{eq:univhqq} are the analogues of Eq.~\eqref{eq:universal}.

All these formulas agree, as functions of the levels and including normalisation, with the couplings reconstructed from $\mathcal N=4$ super Yang--Mills theory. For the neutral towers this tests Eq.~\eqref{eq:Gfull} on $S^5$ at all levels; for the charged towers it shows that the fitted formulas are those required by superconformal symmetry, and tests Eq.~\eqref{eq:Gfull} up to level ten. The couplings computed in type IIB supergravity also agree, including sign and normalisation. Both comparisons are made on the round sphere, and the terms of Eq.~\eqref{eq:Gfull} that matter only around other vacua are tested by the direct evaluation.

The paper is organised as follows. Section~\ref{sec:exft} recalls what we need of $\En6$ ExFT and of the KK fluctuation ansatz. Section~\ref{sec:cubic} explains the structure of the cubic formula and how it is determined from a direct evaluation of the potential. Section~\ref{sec:s5} applies it to AdS$_5\times S^5$ and compares with type IIB supergravity. Section~\ref{sec:scft} compares the results with $\mathcal N=4$ super Yang--Mills theory, and Section~\ref{sec:concl} concludes. The appendices give the reduction of the supergravity term of the formula (Appendix~\ref{app:GXX}), the details of the direct evaluation and of the fit (Appendix~\ref{app:fit}), the comparison with the formula of~\cite{Duboeuf:2023cth} (Appendix~\ref{app:oldformula}), the derivation of Eq.~\eqref{eq:universal} (Appendix~\ref{app:universal}), the details of the superconformal reconstruction (Appendix~\ref{app:scft}), and the data and tests behind each formula (Appendix~\ref{app:data}).

\section{A short review of \texorpdfstring{$\En6$}{E6(6)} Exceptional Field Theory}\label{sec:exft}
We recall only what we need below. See~\cite{Hohm:2013vpa} for more details on ExFT and~\cite{Malek:2020yue,Duboeuf:2023cth} on the fluctuation ansatz, whose conventions we follow.

\subsection{Fields and symmetries}
$\En6$ ExFT describes ten- or eleven-dimensional supergravity with the coordinates split into five ``external'' coordinates $x^\mu$ and ``internal'' coordinates $y^M$. The internal coordinates are formally in the $\mbf{27}$ of $\En6$, $M=1,\dots,27$, but only five or six of them are physical, as explained below. The fields are a metric $g_{\mu\nu}(x,y)$, vectors $\cA_\mu{}^M$ in the $\mbf{27}$, two-forms $\cB_{\mu\nu\,M}$ in the $\obf{27}$, and a symmetric matrix $\cM_{MN}$, the \emph{generalised metric}, which takes values in the coset $\En6/\USp8$. The generalised metric contains the internal metric and the internal components of the form fields. All fields depend on both $x$ and $y$. Internal diffeomorphisms and gauge transformations combine into the \emph{generalised Lie derivative}. On a vector $W^M$ of weight $w$ it reads
\begin{equation}\label{eq:GenLie}
\cL_V W^M=V^N\partial_NW^M-6\,\bbP^M{}_N{}^K{}_L\,W^N\partial_KV^L+w\,W^M\partial_NV^N,
\end{equation}
where $\bbP$ is the projector on the adjoint of $\En6$,
\begin{equation}
\bbP^M{}_N{}^K{}_L=\tfrac1{18}\delta^M_N\delta^K_L+\tfrac16\delta^M_L\delta^K_N-\tfrac53\,d^{MKP}d_{NLP},
\end{equation}
and $d_{MNP}$ is the symmetric invariant tensor of $\En6$, normalised by $d_{MPQ}d^{NPQ}=\delta_M^N$. The derivatives $\partial_M$ obey the \emph{section condition} $d^{MNP}\partial_M\otimes\partial_N=0$ on all fields and products of fields. Its solutions keep six coordinates (eleven-dimensional supergravity) or five (type IIB). For AdS$_5\times S^5$ we use the IIB solution: the fields depend on the five coordinates of the sphere.

The Lagrangian is~\cite{Hohm:2013vpa}
\begin{equation}\label{eq:L}
\cL=\sqrt{|g|}\,\Big(\hat R+\tfrac1{24}\,g^{\mu\nu}\mathcal D_\mu\cM^{MN}\mathcal D_\nu\cM_{MN}-\tfrac14\,\cM_{MN}\cF^{\mu\nu M}\cF_{\mu\nu}{}^N-V(g,\cM)\Big)+\cL_{\rm top}\,.
\end{equation}
Here $\hat R$ is the Ricci scalar of $g$, made covariant under internal diffeomorphisms, $\mathcal D_\mu=\partial_\mu-\cL_{\cA_\mu}$, $\cF$ is the field strength of the vectors, and $\cL_{\rm top}$ is a topological term. None of these terms plays a role for the couplings of three scalars, which come from the potential alone. The potential contains all internal derivatives:
\begin{equation}\label{eq:VExFT}
\begin{aligned}
V(g,\cM)={}&-\tfrac1{24}\,\cM^{MN}\partial_M\cM^{KL}\partial_N\cM_{KL}+\tfrac12\,\cM^{MN}\partial_M\cM^{KL}\partial_L\cM_{NK}\\
&-\tfrac12\,g^{-1}\partial_Mg\,\partial_N\cM^{MN}-\tfrac14\,\cM^{MN}g^{-1}\partial_Mg\,g^{-1}\partial_Ng-\tfrac14\,\cM^{MN}\partial_Mg^{\mu\nu}\partial_Ng_{\mu\nu}\,,
\end{aligned}
\end{equation}
with $g=|\det g_{\mu\nu}|$ and $\cM^{MN}$ the inverse of $\cM_{MN}$.

\subsection{Consistent truncation}\label{sec:ct}
A consistent truncation to five-dimensional maximal supergravity exists when the internal space carries a \emph{twist matrix} $U_M{}^{\uM}(y)\in\En6$ and a function $\rho(y)$ such that the generalised vectors $\cU_{\uM}{}^M=\rho^{-1}(U^{-1})_{\uM}{}^M$ close under Eq.~\eqref{eq:GenLie} with constant coefficients~\cite{Hohm:2014qga,Lee:2014mla},
\begin{equation}\label{eq:frame}
\cL_{\cU_\uM}\cU_{\uN}{}^M=X_{\uM \uN}{}^{\uK}\,\cU_{\uK}{}^M\,.
\end{equation}
The underlined indices $\uM,\uN,\ldots$ are flat $\mbf{27}$ indices. The constants $X_{\uM \uN}{}^{\uK}$ are the \emph{embedding tensor} of the five-dimensional gauged supergravity: they fix its gauge group and its potential. The truncation ansatz writes each ExFT field as the twist matrix times a field of five-dimensional supergravity, e.g.
\begin{equation}
g_{\mu\nu}(x,y)=\rho^{-2}(y)\,g_{\mu\nu}(x),\qquad\cM_{MN}(x,y)=U_M{}^{\uM}(y)\,U_N{}^{\uN}(y)\,M_{\uM \uN}(x)\,,
\end{equation}
where $M_{\uM \uN}$ is the scalar matrix of five-dimensional supergravity. With this ansatz the $y$-dependence factors out of the Lagrangian, and Eq.~\eqref{eq:VExFT} becomes the potential of gauged supergravity~\cite{Hohm:2014qga},
\begin{equation}\label{eq:Vsugra}
V_{\rm sugra}(M)=X_{\uM \uK}{}^{\uQ}X_{\underline{NQ}}{}^{\uK}\,M^{\uM \uN}+\tfrac15\,X_{\uM \uN}{}^{\uK}X_{\underline{LQ}}{}^{\uR}\,M^{\uM \uL}M^{\underline{NQ}}M_{\uK \uR}\,.
\end{equation}
A vacuum is a critical point $M_0$ of $V_{\rm sugra}$. It can always be moved to $M_0=\delta$ by an $\En6$ rotation of the flat indices. This rotation changes $X$ into the ``dressed'' embedding tensor of~\cite{Duboeuf:2023cth}. We always work in this frame, so that flat indices are raised and lowered with $\delta_{\uM \uN}$ and repeated indices are summed.

\subsection{Kaluza--Klein fluctuations}\label{sec:kk}
To describe all the KK modes, and not only those of the truncation, we expand the fluctuations on a basis of scalar functions $\cY_\Sigma(y)$ of the internal space~\cite{Malek:2019eaz,Malek:2020yue}. For a sphere these are the scalar harmonics. For the scalar fields the ansatz is~\cite{Duboeuf:2023cth}
\begin{equation}\label{eq:ansatz}
\cM_{MN}(x,y)=U_M{}^{\uM}(y)\,U_N{}^{\uN}(y)\,\Big[\exp\Big(\sum_\Sigma\phi^{\alpha\Sigma}(x)\,\cY_\Sigma(y)\,\bbT_\alpha\Big)\Big]_{\uM \uN}\,.
\end{equation}
The $\bbT_\alpha$, $\alpha=1,\dots,42$, are the non-compact generators of $\En6$ in the $\mbf{27}$. In our basis they are symmetric matrices, normalised by $\Tr(\bbT_\alpha\bbT_\beta)=\delta_{\alpha\beta}$. The KK scalars are the coefficients $\phi^{\alpha\Sigma}(x)$. We collect them in the $27\times27$ matrices
\begin{equation}\label{eq:P}
P_\Sigma=\phi^{\alpha\Sigma}\,\bbT_\alpha\,,\qquad P(x,y)=\sum_\Sigma P_\Sigma(x)\,\cY_\Sigma(y)\,.
\end{equation}
In the Lagrangian the harmonics appear in two ways only. Derivatives act on them through the generalised Lie derivative along the frame, which defines the matrices $\cT_{\uM}$,
\begin{equation}\label{eq:Tdef}
\cL_{\cU_\uM}\cY_\Sigma=-\cT_{\uM\,\Sigma}{}^\Omega\,\cY_\Omega\,,\qquad[\cT_{\uM},\cT_{\uN}]=X_{\uM \uN}{}^{\uK}\,\cT_{\uK}\,.
\end{equation}
Products of harmonics are integrated over the internal space. For three fields this gives the cubic invariant
\begin{equation}\label{eq:c}
c_{\Sigma\Delta\Gamma}=\avg{\cY_\Sigma\cY_\Delta\cY_\Gamma}\,,
\end{equation}
where $\avg{\cdots}$ is the integral over the internal space, normalised to unit volume. All other derivatives act on the twist matrix and produce the embedding tensor, up to total derivatives (Section~\ref{sec:cubic}). A cubic coupling is therefore a sum of terms built from $X$, $\cT$, $c$ and three matrices $P$. This was used in~\cite{Duboeuf:2023cth} to show that many couplings vanish around any vacuum of the truncation.

With the internal volume normalised to one, and after the rescaling $g_{\mu\nu}\to g_{\mu\nu}/12$ of the five-dimensional metric that sets the AdS radius to one and gives the factor $\tfrac1{12}$ of $\cV$, the five-dimensional Lagrangian of the KK scalars is
\begin{equation}\label{eq:L5}
e^{-1}\cL_5=R-\tfrac1{24}\sum_{\alpha,\Sigma}\partial_\mu\phi^{\alpha\Sigma}\partial^\mu\phi^{\alpha\Sigma}-\cV\,,\qquad\cV=\tfrac1{12}\avg{V}\,.
\end{equation}
The overall factor $1/(16\pi G_5)$ of the action is not written; for $\mathcal N=4$ super Yang--Mills theory with gauge group $\SU N$ it is $N^2/(8\pi^2)$. For constant fluctuations $\avg{V}$ is the supergravity potential~\eqref{eq:Vsugra}; at the $\SO6$ vacuum $V_{\rm sugra}=-144$, so that $\cV=-12$, as required for unit AdS radius. As a check, a fluctuation of the five-dimensional supergravity fields (KK level 0) in the $\mbf{20}'$ of $\SO6$ has $\cV=-12+\tfrac1{24}\,m^2\sum_\alpha(\phi^\alpha)^2+\dots$ with $m^2=-4$, as expected.

\subsection{The case of \texorpdfstring{AdS$_5\times S^5$}{AdS5 x S5}}\label{sec:s5review}
The round $S^5$ gives the $\SO6$ gauged supergravity. We describe the sphere by its embedding in $\mathbb R^6$, $Y^aY^a=1$, $a=1,\dots,6$. Under $\SL6\times\SL2\subset\En6$ the $\mbf{27}$ splits as $(\mbf{15},\mbf1)\oplus(\obf6,\mbf2)$. We write its components as $V^{ab}=-V^{ba}$ and $W_{a\,u}$, $u=1,2$. The embedding tensor is~\cite{Duboeuf:2023cth}
\begin{equation}\label{eq:XS5}
X_{ab,cd}{}^{ef}=2\sqrt2\,\delta_{[a}^{[e}\delta^{\vphantom{[}}_{b][c}\delta_{d]}^{f]}\,,\qquad
X_{ab}{}^{cu}{}_{dv}=-\sqrt2\,\delta_{[a}^{c\vphantom{[}}\delta^{\vphantom{[}}_{b]d}\,\delta^{u\vphantom{[}}_{v}\,,
\end{equation}
and all other components vanish. Accordingly we split the flat index as $\uM=(A,\,a u)$, where $A=[ab]$, $A=1,\dots,15$, labels the $(\mbf{15},\mbf1)$ and $(a u)$ the $(\obf6,\mbf2)$. Only the first fifteen directions act on the harmonics:
\begin{equation}
\cT_{\uM}=(\cT_A,\,0)\,,
\end{equation}
where $\cT_A$ acts on the harmonics as an infinitesimal $\SO6$ rotation, given explicitly in Eq.~\eqref{eq:SO6dict}.

The scalar harmonics of level $n$ are the homogeneous harmonic polynomials of degree $n$ in $Y^a$; the KK level of a field is the level of the harmonic that multiplies it. The harmonics of level $n$ form the representation $[n,0,0]$ of $\SO6$. We use $\SO6$ Dynkin labels throughout, so that $[n,0,0]$ is the representation $[0,n,0]$ of $\SU4$, and an orthonormal basis of harmonics, $\avg{\cY_\Sigma\cY_\Omega}=\delta_{\Sigma\Omega}$; nothing below depends on this choice.

Under $\SO6\times\SO2$, where $\SO2$ is the compact part of the $\SL2$ of type IIB, the $\mbf{42}$ decomposes as
\begin{equation}
\mbf{42}\to\mbf{20}'_0\oplus\mbf{10}_{+1}\oplus\obf{10}_{-1}\oplus\mbf1_{+2}\oplus\mbf1_{-2}\,,
\end{equation}
where the subscript is the $\SO2$ charge. At level $n$ the scalars $\phi^{\alpha\Sigma}$ are in $\mbf{42}\otimes[n,0,0]$. Some of them are Goldstone modes, eaten by the massive vectors and the massive gravitons~\cite{Duboeuf:2023cth}. The others are physical, and they form the nine towers of Table~\ref{tab:towers}. The conformal dimension is $\Delta=2+\sqrt{4+m^2}$, which agrees with the known spectrum~\cite{Kim:1985ez}.
\begin{table}[t]
\centering
\begin{tabular}{@{}l|c|c|c|l@{}}
\toprule
tower & $\SO2$ charge & origin & $\SO6$ representation & $\Delta$\\
\midrule
$s$ & $0$ & $\mbf{20}'$ & $[n+2,0,0]$ & $n+2$\\
$u$ & $0$ & $\mbf{20}'$ & $[n-2,2,2]$ & $n+4$\\
$t$ & $0$ & $\mbf{20}'$ & $[n-2,0,0]$ & $n+6$\\
$v_\pm$ & $\pm1$ & $\mbf{10}\oplus\obf{10}$ & $[n,2,0]$, $[n,0,2]$ & $n+3$\\
$w_\pm$ & $\pm1$ & $\mbf{10}\oplus\obf{10}$ & $[n-2,0,2]$, $[n-2,2,0]$ & $n+5$\\
$f_\pm$ & $\pm2$ & $\mbf1_{\pm2}$ & $[n,0,0]$ & $n+4$\\
\bottomrule
\end{tabular}
\caption{The physical scalar fields at ExFT level $n$. The $s$ tower contains the chiral primaries. At equal charge, the representations of $v$ and $w$ have opposite chirality: $[n,2,0]$ for $v_+$ and $[n-2,0,2]$ for $w_+$.}\label{tab:towers}
\end{table}
The tower $s$ contains the scalars dual to the chiral primary operators of $\mathcal N=4$ super Yang--Mills, and $s$ and $t$ are the fields of~\cite{Lee:1998bxa,Arutyunov:1999en,Bastianelli:1999vm} with $\SO6$ label $k=n+2$ and $k=n-2$. The tower $u$ is the scalar $\phi^I$ of~\cite{Arutyunov:1999en}, which comes from the traceless part of the metric on $S^5$.\footnote{In~\cite{Duboeuf:2023cth} this scalar was identified with a Goldstone mode of the massive gravitons. This identification was incorrect.} Each of $s$, $t$ and $u$ appears exactly once in $\mbf{20}'\otimes[n,0,0]$. The states of each of these towers can therefore be obtained by projecting onto the corresponding eigenvalue of the $\SO6$ Casimir operator, without diagonalising a mass matrix. The same holds for the charged towers, once the $\SO2$ charge is fixed.

\section{The cubic formula}\label{sec:cubic}
We write the cubic part of the potential in Eq.~\eqref{eq:L5} as
\begin{equation}\label{eq:lambda}
\cV_3=\lambda(\phi,\phi,\phi)\,,
\end{equation}
where $\lambda$ is a symmetric trilinear form in the fluctuations. For three distinct fields, $\lambda(\phi_1,\phi_2,\phi_3)$ is one sixth of the coefficient of $\phi_1\phi_2\phi_3$ in $\cV$. We also use
\begin{equation}\label{eq:defG}
\cG(\phi_1,\phi_2,\phi_3)=-6\,\lambda(\phi_1,\phi_2,\phi_3)\,,
\end{equation}
which is the coefficient of $\phi_1\phi_2\phi_3$ in the Lagrangian. This is the normalisation of~\cite{Duboeuf:2023cth}.

With the exponential ansatz~\eqref{eq:ansatz}, the kinetic term of $\cM$ has no cubic term in the scalars: the external derivatives act only on scalar fields $P_\Sigma$, and $\Tr(\partial_\mu\cM^{-1}\partial^\mu\cM)=-\Tr(\partial_\mu P\,\partial^\mu P)+O(P^4)$. There is therefore no cubic coupling with two external derivatives, and no field redefinition is needed to remove one.

The scalar cubic couplings thus come from the potential alone, and their form follows from counting internal derivatives. For three scalar fluctuations the vectors, the two-forms and the fluctuation of the external metric vanish, so that $\hat R$, $\cL_{\rm top}$ and the kinetic term of the vectors contain no internal derivative. Every term of the potential~\eqref{eq:VExFT} contains exactly two internal derivatives. With the ansatz~\eqref{eq:ansatz}, each of them acts either on a harmonic in $P(y)$, which by Eq.~\eqref{eq:Tdef} gives a matrix $\cT$, or on the twist matrix and $\rho$. In the second case it gives, up to total derivatives on the internal space, an embedding tensor $X$, as in the reduction of the potential to Eq.~\eqref{eq:Vsugra}~\cite{Hohm:2014qga} and in the KK spectroscopy of~\cite{Malek:2019eaz,Malek:2020yue,Duboeuf:2023cth}. Each term of the cubic potential is therefore of the form $X^{2-k}\cT^{k}$ with $k=0,1,2$.

Since $X$ and $\cT$ are constant, the only remaining dependence on the internal coordinates is a product of three harmonics, whose integral is $c_{\Sigma\Delta\Gamma}$, with the matrices $\cT$ acting on its indices. The flat indices are contracted with $\delta_{\uM\uN}$, the background value of $M$, and no other invariant tensor appears: the potential~\eqref{eq:VExFT} is built from $\cM$ alone, so the tensor $d_{MNK}$ does not enter it explicitly. This gives
\begin{equation}\label{eq:Gstructure}
\cG=\tfrac12\,G\,,\qquad G=G_{XX}+G_{X\cT}+G_{\cT\cT}\,,
\end{equation}
where the three terms contain two, one and no $X$. The terms with $\cT$ appear only for KK modes.

The split between $G_{X\cT}$ and $G_{\cT\cT}$ is not unique. For all the vacua considered here the matrices $\cT_{\uM}$ are combinations of those of the round sphere, which act on functions as Killing vectors (Section~\ref{sec:s5review}). The integral of $\cT_{\uM}f$ therefore vanishes for any function $f$, and $c$ is invariant,
\begin{equation}
\cT_{\uM\,\Sigma}{}^\Lambda c_{\Lambda\Delta\Gamma}+\cT_{\uM\,\Delta}{}^\Lambda c_{\Sigma\Lambda\Gamma}+\cT_{\uM\,\Gamma}{}^\Lambda c_{\Sigma\Delta\Lambda}=0\,.
\end{equation}
This identity moves a $\cT$ from one field to the others, and the commutator in Eq.~\eqref{eq:Tdef} trades the antisymmetric part of two $\cT$'s acting on the same field for a term $X\cT$; this is why the formula below contains a term with two $\cT$'s on the same field, although the potential~\eqref{eq:VExFT} contains only first derivatives. Neither identity turns a term with $\cT$'s into one without, so $G_{XX}$ is unambiguous: it is obtained with fluctuations that are constant on the internal space, where the potential reduces to the supergravity potential~\eqref{eq:Vsugra}.

Couplings involving Goldstone modes have no physical meaning, so terms that vanish whenever the three fields are physical can be added to $G$ freely;~\cite{Duboeuf:2023cth} used this freedom to simplify the formula. In what follows we only consider couplings of three physical fields.

The analytic derivation of $G_{XX}$, $G_{X\cT}$, $G_{\cT\cT}$ from Eq.~\eqref{eq:VExFT} is long. We therefore proceed differently: we first build a direct numerical evaluation of the couplings (Section~\ref{sec:oracle}), and then determine the formula by requiring that it reproduces this evaluation (Section~\ref{sec:bootstrap}).

\subsection{Direct evaluation of the potential}\label{sec:oracle}
The idea is to insert the ansatz~\eqref{eq:ansatz} into the ExFT potential~\eqref{eq:VExFT} as it stands, without any symbolic expansion, and to extract the cubic term numerically. We call this the \emph{direct evaluation}. We build the twist matrix of $S^5$ explicitly~\cite{Hohm:2014qga}; for a vacuum other than the round sphere, we insert the coset representative of the vacuum between $U$ and the exponential. The density of the potential contains a total derivative, which is singular at the equator of the coordinates we use. Instead of the density, we therefore evaluate the field equation of one of the three fields, contracted with its fluctuation, to which a total derivative does not contribute, and take its part bilinear in the two other fields. All the derivatives involved, along the sphere and with respect to the fluctuations, are computed exactly by automatic differentiation~\cite{jax}, and the resulting integrand, a polynomial on the sphere, is fitted on a basis of monomials, which are integrated exactly. The method is slow, but it relies on no prior expansion of the potential, and it works around any vacuum of the truncation. Its details and its accuracy are given in Appendix~\ref{app:fit}.

\subsection{Determination of the formula}\label{sec:bootstrap}
We start with the $XX$ term. Since $G_{XX}$ contains no derivative of the harmonics, it is the cubic term of the supergravity potential~\eqref{eq:Vsugra}, multiplied by $c$:
\begin{equation}\label{eq:GXX}
G_{XX}=-c^{\Sigma\Delta\Gamma}\,V_3(P_\Sigma,P_\Delta,P_\Gamma)\,,
\end{equation}
where the indices of $c$ are raised with $\delta$, $V_3(P,P,P)$ is the cubic coefficient of $P$ in $V_{\rm sugra}(e^{P})$ and $V_3(\cdot,\cdot,\cdot)$ is its symmetric trilinear form. This term must be evaluated on all 42 directions, and not only on the physical level-0 fields: at higher levels the matrix $P(y)$ has components along all 42 directions, including those that are Goldstone modes around vacua with broken gauge symmetry. A short expression of $G_{XX}$, valid at any point of the scalar manifold, is
\begin{equation}\label{eq:GXX4}
\begin{aligned}
G_{XX}=c^{\Sigma\Delta\Gamma}\Big[&\tfrac16\,X_{\uM \uN}{}^{\uK}X_{\uL \uK}{}^{\uN}\,(P_\Sigma P_\Delta P_\Gamma)_{\uM \uL}+\tfrac18\,X_{\uM \uN}{}^{\uK}X_{\uL \uN}{}^{\uK}\,(P_\Sigma P_\Delta P_\Gamma)_{\uM \uL}\\
&+\tfrac5{12}\,X_{\uM \uN}{}^{\uK}X_{\uL \uQ}{}^{\uK}\,(P_\Sigma P_\Delta)_{\uM \uL}(P_\Gamma)_{\uN \uQ}\\
&+\tfrac14\,X_{\uM \uN}{}^{\uK}X_{\uL \uQ}{}^{\uR}\,(P_\Sigma)_{\uM \uQ}(P_\Delta)_{\uN \uL}(P_\Gamma)_{\uK \uR}\Big]\,.
\end{aligned}
\end{equation}
The reduction from the direct expansion of Eq.~\eqref{eq:Vsugra}, which has eleven terms, to four uses that the generators are in $\mathfrak e_{6(6)}$ and the linear constraint on $X$; it is given in Appendix~\ref{app:GXX}.

For $G_{X\cT}$ and $G_{\cT\cT}$ we make a general ansatz, as allowed by the structure~\eqref{eq:Gstructure}: all contractions of $X_{\uM\uN}{}^{\uK}$, of one matrix $\cT_{\uN}$ acting on one of the three fields, of the two other matrices $P$ and of $c$ for $G_{X\cT}$, and likewise with two matrices $\cT$ for $G_{\cT\cT}$. For instance,
\begin{align}\label{eq:egcontractions}
	&\cT_{\uN\Sigma}{}^\Lambda c_{\Lambda\Delta\Gamma}\,X_{\uM\uN}{}^{\uK}\,(P_\Sigma)_{\uM\uK}\,\Tr(P_\Delta P_\Gamma)\,, &
	&\cT_{\uM\Sigma}{}^\Lambda\cT_{\uM\Lambda}{}^\Omega c_{\Omega\Delta\Gamma}\,\Tr(P_\Sigma P_\Delta P_\Gamma)\,,\nonumber\\
	&\cT_{\uN\Sigma}{}^\Lambda c_{\Lambda\Delta\Gamma}\,X_{\uM\uK}{}^{\uN}\,(P_\Delta P_\Gamma P_\Sigma)_{\uM\uK}\,, &
	&\cT_{\uM\Sigma}{}^\Lambda\cT_{\uN\Delta}{}^\Omega c_{\Lambda\Omega\Gamma}\,(P_\Sigma)_{\uM\uN}\,\Tr(P_\Delta P_\Gamma)\,,\\
	&\cT_{\uN\Sigma}{}^\Lambda c_{\Lambda\Delta\Gamma}\,X_{\uK\uM}{}^{\uK}\,(P_\Sigma P_\Delta P_\Gamma)_{\uM\uN}\,, &
	&\cT_{\uN\Sigma}{}^\Lambda\cT_{\uM\Lambda}{}^\Omega c_{\Omega\Delta\Gamma}\,(P_\Sigma P_\Delta P_\Gamma)_{\uM\uN}\,,\nonumber\\
	&\cT_{\uN\Sigma}{}^\Lambda c_{\Lambda\Delta\Gamma}\,X_{\uM\uK}{}^{\uL}\,(P_\Delta)_{\uN\uL}\,(P_\Sigma P_\Gamma)_{\uM\uK}\,, &
	&\cT_{\uM\Sigma}{}^\Lambda\cT_{\uN\Lambda}{}^\Omega c_{\Omega\Delta\Gamma}\,(P_\Delta)_{\uM\uN}\,\Tr(P_\Sigma P_\Gamma)\,.\nonumber
\end{align}
This gives 808 structures. Many of them vanish identically or are linearly dependent, because of the symmetries of $P$ and $c$, the fact that $X_{\uM}$ is in $\mathfrak e_{6(6)}$, the linear and quadratic constraints on $X$, and identities of $\En6$; we do not remove them from the ansatz, except for the traces $\Tr P_\Sigma$, which vanish trivially. We fix the coefficients by requiring that the formula reproduces the direct evaluation.

For the fit we use three vacua of $\SO6$ gauged supergravity, around which the couplings have less symmetry than on the round sphere: the $\SO5$-invariant vacuum~\cite{Gunaydin:1985cu,Khavaev:1998fb}, the $\mathcal N=2$ $\SU2\times\U1$-invariant vacuum~\cite{Khavaev:1998fb,Pilch:2000ej}, and the $\SU2\times\U1\times\U1$-invariant vacuum~\cite{Khavaev:1998fb}. The $\SO5$ and $\SU2\times\U1\times\U1$ vacua are not supersymmetric. We use couplings of three physical fields at KK levels $(n_1,n_2,n_3)=(0,1,1)$, where the KK level of a field is the level of the harmonic that multiplies it. On these couplings the 808 structures span a space of dimension nine, and fitting nine independent structures to the direct evaluation gives an exact fit with simple rational coefficients, three of which vanish. Writing $(P_\Sigma,P_\Delta,P_\Gamma)$ for the three fields, we find
\begin{equation}\label{eq:Gfull}
\begin{aligned}
G_{X\cT}={}&\cT_{\uN\Sigma}{}^\Lambda c_{\Lambda\Delta\Gamma}\Big[-\tfrac32\,X_{\uM \uN}{}^{\uK}(P_\Sigma P_\Delta P_\Gamma)_{\uM \uK}+\tfrac92\,X_{\uM \uN}{}^{\uK}(P_\Delta P_\Gamma P_\Sigma)_{\uM \uK}\\
&\hspace{6em}-6\,X_{\uM \uL}{}^{\uK}(P_\Sigma)_{\uL \uN}(P_\Delta P_\Gamma)_{\uM \uK}\Big]\,,\\
G_{\cT\cT}={}&6\,\cT_{\uM\Sigma}{}^\Lambda\cT_{\uN\Lambda}{}^\Omega c_{\Omega\Delta\Gamma}\,(P_\Delta P_\Sigma P_\Gamma)_{\uM \uN}\\
&+\cT_{\uM\Sigma}{}^\Lambda\cT_{\uN\Delta}{}^\Omega c_{\Lambda\Omega\Gamma}\Big[6\,(P_\Sigma P_\Delta P_\Gamma)_{\uM \uN}+\tfrac12\,\Tr(P_\Sigma P_\Delta)\,(P_\Gamma)_{\uM \uN}\Big]\,,
\end{aligned}
\end{equation}
together with Eq.~\eqref{eq:GXX4}, this gives the coupling of three physical fields,
\begin{equation}\label{eq:lamG}
\lambda(\phi_1,\phi_2,\phi_3)=-\tfrac1{12}\,G(\phi_1,\phi_2,\phi_3)\,,
\end{equation}
where $G(\phi_1,\phi_2,\phi_3)$ is the average of Eqs.~\eqref{eq:GXX4}--\eqref{eq:Gfull} over the six orderings of the three fields, so that $\cG=\tfrac12G=-6\lambda$.

On physical fields the 808 structures span a space of dimension 9 at levels $(0,1,1)$, and the same space at all the higher levels where we computed it, up to $(1,2,3)$ (Appendix~\ref{app:fit}). The fit at $(0,1,1)$ therefore fixes the formula at these levels, and the tests at higher levels check that the direct evaluation lies in the span of the ansatz. At higher levels we compared Eq.~\eqref{eq:Gfull} with the direct evaluation, without changing anything, up to levels $(1,3,4)$ around all four vacua, two of which are non-supersymmetric. Harmonic structures that vanish at all lower levels appear at levels $(2,2,2)$, $(1,2,3)$ and $(1,3,4)$, and the formula agrees with the direct evaluation everywhere, within the accuracy of the latter (Appendix~\ref{app:fit}). That the direct evaluation lies in the span of the ansatz at all the levels tested is consistent with the completeness of the ansatz expected from the structure~\eqref{eq:Gstructure}.

The formula of~\cite{Duboeuf:2023cth} differs from Eq.~\eqref{eq:Gfull} (Appendix~\ref{app:oldformula}). On the round sphere, once one of its prefactors is corrected, it coincides with Eq.~\eqref{eq:Gfull}. The comparisons on AdS$_5\times S^5$ of Sections~\ref{sec:iib} and~\ref{sec:scft} therefore do not test the terms that distinguish the two formulas around other vacua; these terms are tested only by the direct evaluation.

Finally, the trace $h^\mu{}_\mu$ of the metric fluctuation could mix with the scalars, which would require a field redefinition before reading off the couplings. We extended the direct evaluation to a Weyl rescaling of the external metric, expanded on the harmonics. Around all four vacua its quadratic mixing with the physical scalars vanishes at the levels we checked (Appendix~\ref{app:fit}). On the round sphere the Weyl mode at level $k$ is in $[k,0,0]$, and $\SO6$ allows it to mix with the scalars $s$ at level $k-2$, with the scalars $t$ at level $k+2$, and with the Goldstone mode at level $k$ that is absorbed by the massive graviton~\cite{Malek:2020yue}. We checked the first two cases up to $k=4$ and $k=2$ respectively: only the Goldstone modes mix. Eq.~\eqref{eq:Gfull} reproduces the cubic term of the potential whatever the mixing; that this term is the physical coupling relies on this test and, on the round sphere, is also confirmed by the comparison with $\mathcal N=4$ super Yang--Mills theory (Section~\ref{sec:scft}).

\section{Reduction to \texorpdfstring{AdS$_5\times S^5$}{AdS5 x S5}}\label{sec:s5}
On AdS$_5\times S^5$ we now evaluate Eq.~\eqref{eq:Gfull} for the physical towers of Table~\ref{tab:towers}. We trade the $27\times27$ matrices and the harmonic indices for ordinary fields on $\mathbb R^6$. The formula then becomes an integral over the sphere of a local expression in these fields, which can be computed numerically at high levels and, in a second step, analytically.

\subsection{Fields on the sphere and extraction of the couplings}\label{sec:extraction}
At a point $Y$ of the sphere, the matrix $P(Y)=\sum_\Sigma P_\Sigma\cY_\Sigma(Y)$ is an element of the non-compact part of $\mathfrak e_{6(6)}$. We write it in terms of $\SO6$ tensors, using the components $V^{ab}$ and $W_{au}$ of the $\mbf{27}$ introduced in Section~\ref{sec:s5review}. There are three cases, according to the absolute value of the $\SO2$ charge of the fluctuation.

For a fluctuation of the neutral towers, $P(Y)$ lies in the $\mbf{20}'$ and is described by a symmetric traceless $6\times6$ matrix,
\begin{equation}\label{eq:phiab}
\phi_{ab}(Y)=\sum_\Sigma\phi_{ab}^{\ \Sigma}\,\cY_\Sigma(Y)\,,
\end{equation}
where $\phi_{ab}^{\ \Sigma}$ are the components of $\phi^{\alpha\Sigma}$ along the $\mbf{20}'$. It acts on the $\mbf{27}$ as $V^{ab}\mapsto\phi_{ac}V^{cb}+\phi_{bc}V^{ac}$ and $W_{au}\mapsto-\phi_{ca}W_{cu}$. For a field of level $n$, each entry of $\phi_{ab}(Y)$ is a harmonic polynomial of degree $n$, and we extend it to $\mathbb R^6$ as such. Derivatives $\partial_a=\partial/\partial Y^a$ below are derivatives of these polynomials, and repeated indices $a,b,\dots$ are summed.

For a fluctuation of the charged towers $v$ and $w$, $P(Y)$ lies in the $\mbf{10}\oplus\obf{10}$ and is described by a complex three-form $\omega_{abc}(Y)$: the block of $P(Y)$ that maps $W_{c1}$ to $V^{ab}$ is $\omega_{abc}$, and the block that maps $W_{c2}$ to $V^{ab}$ is its Hodge dual $*\omega$, defined with $\varepsilon_{123456}=1$. The blocks that map $V$ to $W$ follow from $P^T=P$. Charge eigenstates are self-dual or anti-self-dual, $*\omega=\pm i\,\omega$.

For a fluctuation of the towers $f_\pm$, $P(Y)$ lies in the $\mbf1_{+2}\oplus\mbf1_{-2}$, spanned by the unit generators $e_{\rm dil}$ and $e_{\rm ax}$ of the dilaton and the axion. They act on the doublet $W_{au}$ as $\sigma_3\otimes\mathds 1_6$ and $\sigma_1\otimes\mathds 1_6$ up to normalisation, where $\sigma_1$, $\sigma_3$ are Pauli matrices acting on the index $u$. The fields of charge $\pm2$ are $P=\chi\,\mathsf f_\pm$, with $\mathsf f_\pm=(e_{\rm dil}\mp i\,e_{\rm ax})/\sqrt2$ and $\chi(Y)$ a complex function, so that a real fluctuation $\chi_{\rm d}\,e_{\rm dil}+\chi_{\rm a}\,e_{\rm ax}$ has $\chi_\pm=(\chi_{\rm d}\pm i\,\chi_{\rm a})/\sqrt2$.

The normalisations of the three kinds of fields follow from $\Tr(\bbT_\alpha\bbT_\beta)=\delta_{\alpha\beta}$:
\begin{equation}\label{eq:normfields}
\Tr(PP')=6\,\phi_{ab}\phi'_{ab}\,,\qquad\Tr(PP')=\omega_{abc}\,\omega'_{abc}\,,\qquad\Tr(PP')=\chi\chi'\quad(P\propto\mathsf f_+,\ P'\propto\mathsf f_-)\,,
\end{equation}
where all indices are summed.

For the charged towers, $\lambda$ is evaluated on charge eigenstates as a trilinear form, without complex conjugation, and a bar denotes a field of the tower of opposite charge, as in the channel $s\,v\,\bar v$. To see that this gives the usual normalisation, let $\psi$ and $\psi'$ be states of charge $q$, normalised by $\sum_{\alpha,\Sigma}|\psi^{\alpha\Sigma}|^2=1$, and write the real fields as $z\psi+\bar z\bar\psi$ and $z'\psi'+\bar z'\bar\psi'$, with complex amplitudes $z$ and $z'$. By Eq.~\eqref{eq:L5} the kinetic term of $z$ is $-\tfrac1{12}|\partial z|^2$, and for a real neutral field $\phi$ the potential contains $6\,\lambda(\phi,\psi,\bar\psi')\,\phi\,z\,\bar z'+{\rm c.c.}$ The canonical fields and the coefficient $\cG=-6\lambda$ are thus related to $\lambda$ as for three real fields, and reversing all charges replaces $\lambda$ by $\bar\lambda$.

On the sphere, the matrices $\cT_A$ act on functions through the Killing vectors of $\SO6$,
\begin{equation}\label{eq:Kij}
K_{ab}=Y_a\partial_b-Y_b\partial_a\,.
\end{equation}
We label the components $V^{ab}$ of the $(\mbf{15},\mbf1)$ by $A=[ab]$, $a<b$, and use the basis of antisymmetric matrices $(E_{[ab]})_{cd}=\delta_{ac}\delta_{bd}-\delta_{ad}\delta_{bc}$, normalised by $\Tr(E_AE_B)=-2\delta_{AB}$. The action of $\cT_A$ and the components of $P$ and $X$ with all indices in the $(\mbf{15},\mbf1)$ are then
\begin{equation}\label{eq:SO6dict}
\begin{gathered}
\cT_A=-\tfrac12\,(E_A)_{ab}K_{ab}\,,\\
(P)_{AB}=\tfrac12\Tr\big(E_A^T\,(\phi E_B+E_B\phi)\big)\,,\qquad X_{AB}{}^C=\tfrac12\Tr\big(E_A^T\,[E_B,E_C]\big)\,.
\end{gathered}
\end{equation}
The other components of $X$ are those of Eq.~\eqref{eq:XS5}, and the other blocks of $P$ were given above. Since $\cT_{\uM}$ vanishes on the $(\obf6,\mbf2)$, every flat index of Eq.~\eqref{eq:Gfull} carried by a $\cT$ runs only over the fifteen values $A$.

Since $c_{\Sigma\Delta\Gamma}=\avg{\cY_\Sigma\cY_\Delta\cY_\Gamma}$, every term of Eq.~\eqref{eq:Gfull} is the sphere integral of a product of three fields at the same point. For instance
\begin{equation}\label{eq:pointwise}
\cT_{A\Sigma}{}^\Lambda\cT_{B\Delta}{}^\Omega c_{\Lambda\Omega\Gamma}\,\Tr(P_\Sigma P_\Delta)\,(P_\Gamma)_{AB}=\avg{\Tr\big[(\cT_AP_1)(\cT_BP_2)\big]\,(P_3)_{AB}}\,,
\end{equation}
where $P_i(Y)$ is the matrix of the $i$-th field and $\cT_A$ acts on it as the differential operator~\eqref{eq:SO6dict}. The coupling is thus the integral over $S^5$ of a local expression in the three fields, with at most two derivatives. For the neutral towers only $\delta_{ab}$ and the action of $\SO6$ appear in this expression; in particular the totally antisymmetric tensor $\varepsilon_{abcdef}$ never does. For the charged towers it enters through the Hodge dual in $P$.

We evaluate these integrals numerically on random states. For each tower, a random state at level $n$ is obtained by projecting a random fluctuation onto the right eigenspace of the $\SO6$ Casimir operator, as explained in Section~\ref{sec:s5review}; the projected states are mass eigenstates and orthogonal to the Goldstone modes. Since the Killing vectors preserve the degree of homogeneous polynomials, the integrand is a polynomial of degree $n_1+n_2+n_3$, which we integrate exactly with a cubature rule on $S^5$. No tensor $c_{\Sigma\Delta\Gamma}$ needs to be stored, and the cost grows linearly with the number of cubature points. This allows us to compute couplings up to levels $n_i\le10$.

It remains to turn the numbers into formulas. For three given towers and levels $(n_1,n_2,n_3)$, the coupling is an $\SO6$-invariant trilinear form on the three representations. If there is a single invariant, the coupling takes the form
\begin{equation}\label{eq:defg}
\cG(n_1,n_2,n_3)=g(n_1,n_2,n_3)\,I(n_1,n_2,n_3)\,,
\end{equation}
with $I$ any non-zero invariant contraction of the three fields. We compute $\cG/I$ on random states, check that it does not depend on the states, and fit it as a polynomial or rational function of the levels.

This form of $g$ follows from the structure of Eq.~\eqref{eq:Gfull}. The embedding tensor is constant on the sphere and brings no dependence on the levels; this dependence comes only from the operators $\cT$ acting on the harmonics. Each $\cT_A$ acts as a Killing vector, a first-order differential operator, and each term of Eq.~\eqref{eq:Gfull} contains at most two of them. The coupling is thus a combination of $J$ and of contractions with at most two derivatives, and the integrations by parts that relate these contractions on the sphere only bring factors linear in the levels, such as $Y^a\partial_a=n$ on a homogeneous polynomial of degree $n$. Written in this basis, the coupling has coefficients that are polynomials of degree at most two in the levels, as in Eq.~\eqref{eq:universal} below. Reducing these contractions to a single invariant $I$, by integrations by parts on the sphere, produces further polynomial factors, and the choice of $I$ can produce a denominator. For $suu$, for instance, the denominator $(n_1+1)(n_1+2)$ in Table~\ref{tab:summary} comes from the relation between $Y\!\cdot\phi_1\cdot Y$ and the potential of $\phi_1$ (Appendix~\ref{app:universal}), not from the coupling itself. No square roots arise: each state is already a mass eigenstate, so no mass matrix is diagonalised, and since $\cG$ and $I$ are evaluated on the same states, their ratio involves no Clebsch--Gordan coefficients.

When there are several invariants, we look instead for the combination of candidate contractions that reproduces $\cG$ on more random states than there are candidates; for $uuu$, where $\SO6$ allows up to fifteen invariants, the candidates are restricted by the local form of the couplings (Section~\ref{sec:master}). We accept a fit only if its coefficients are simple rationals and if it predicts, without change, couplings that were not used in the fit (leave-one-out for the neutral towers, higher levels for the charged towers; Appendix~\ref{app:data}). For the neutral towers we also derive these formulas from Eq.~\eqref{eq:Gfull}, in Section~\ref{sec:master}.

\subsection{Cubic couplings of all scalar towers}\label{sec:explicit}
Throughout this section $n_1,n_2,n_3$ are the levels of the three fields in the order of the name of the channel, and
\begin{equation}
\sigma=n_1+n_2+n_3\,,\qquad\beta_i=\tfrac12\sigma-n_i\,.
\end{equation}
The harmonics can only couple if $\beta_i\ge0$ for all $i$ and $\sigma$ is even.

The couplings are written with a few $\SO6$-invariant contractions of the fields. For three neutral fields we use
\begin{equation}\label{eq:J}
J=\avg{\Tr\big(\phi_1\phi_2\phi_3\big)}=c_{\Sigma_1\Sigma_2\Sigma_3}\Tr\big(\phi_1^{\Sigma_1}\phi_2^{\Sigma_2}\phi_3^{\Sigma_3}\big)\,,
\end{equation}
and the two-derivative contractions
\begin{equation}\label{eq:DS}
D_3=2\sum_k\avg{(\partial_c\phi_{i\,ab})(\partial_a\phi_{j\,cd})\,\phi_{k\,bd}}\,,\qquad S=\sum_k\avg{\phi_{k\,ce}\,(K_{cd}\,\phi_{i\,ab})(K_{ed}\,\phi_{j\,ab})}\,,
\end{equation}
where in each term $(i,j,k)$ is a permutation of $(1,2,3)$. For the charged towers, charge conservation leaves fifteen channels: $N\,q\,\bar q'$ with $N\in\{s,t,u\}$ and $q\bar q'\in\{v\bar v,v\bar w,w\bar w,f\bar f\}$, and $q\,q'\,\bar f$ with $qq'\in\{vv,vw,ww\}$. The other channels violate charge conservation, and we checked numerically that they vanish. Together with the ten neutral channels, this makes 25 families. The natural variable for the three-form is the two-form
\begin{equation}\label{eq:Bdef}
B_{ab}=Y_c\,\omega_{cab}\,,
\end{equation}
which is homogeneous of degree $n+1$; on the sphere $\omega_{abc}\bar\omega_{abc}=6\,B_{ab}\bar B_{ab}$ for a charge eigenstate. We write $\phi$ for the neutral field, $B$ and $B'$ for the two-forms of the first and second charged fields of the channel, and $\chi$, $\chi'$ for the functions of the fields of the towers $f_\pm$, in the order in which they appear, and use
\begin{equation}\label{eq:JqK}
J_q=\avg{\phi_{ab}B_{ac}B'_{bc}}\,,\qquad K=\avg{B_{ab}B'_{ab}\,\chi}\,.
\end{equation}

Table~\ref{tab:summary} gives the cubic couplings of all scalar towers, and the rest of this section explains its structure. The couplings of the neutral towers were fitted, like those of the charged towers, and also derived from Eq.~\eqref{eq:Gfull} at all levels (Section~\ref{sec:master} and Appendix~\ref{app:universal}); both rely on Eq.~\eqref{eq:Gfull}, and only the comparison with $\mathcal N=4$ super Yang--Mills theory is independent of it. Those of the charged towers were fitted to couplings computed with $n_i\le6$, and predict without change the couplings at levels $7$ and $8$ (Appendix~\ref{app:data}). All agree at all levels with $\mathcal N=4$ super Yang--Mills theory (Section~\ref{sec:scft}). Apart from $g_{sss}$, which is the function of~\cite{Duboeuf:2023cth}, and from the couplings computed in type IIB supergravity, which are marked in the table, the neutral couplings with a single invariant are new as supergravity results.
\begin{table}[tp]
\centering\small
\renewcommand{\arraystretch}{1.25}
\begin{tabular}{@{}l|l|l|c|l@{}}
\toprule
channel & $\cG$ & $g$ & status & IIB\\
\midrule
$sss$ & $g\,J$ & $\tfrac14(\sigma+2)(\sigma+4)$ & f, d & \cite{Lee:1998bxa,Bastianelli:1999vm}\\
$sst$ & $g\,J$ & $\beta_3(\beta_3-1)$ & f, d & \cite{Arutyunov:1999en,Bastianelli:1999vm}\\
$ssu$ & $g\,J$ & $\tfrac12\beta_3(\sigma+4)$ & f, d & \cite{Arutyunov:1999en}\\
$stt$ & $g\,J$ & $(\beta_1+2)(\beta_1+3)$ & f, d & \cite{Bastianelli:1999vm}\\
$stu$ & $g\,J$ & $-\beta_2(\beta_1+2)$ & f, d & \\
$ttt$ & $g\,J$ & $\tfrac14(\sigma+8)(\sigma+10)$ & f, d & \cite{Bastianelli:1999vm}\\
$ttu$ & $g\,J$ & $\tfrac12(\beta_3+2)(\sigma+8)$ & f, d & \\
$suu$ & $g\avg{(Y\!\cdot\phi_1\cdot Y)\Tr(\phi_2\phi_3)}$ & $\dfrac{(\beta_1+1)(\beta_2+1)(\beta_3+1)(\sigma+6)}{(n_1+1)(n_1+2)}$ & f, d & \\[6pt]
$tuu$ & $g\avg{(Y\!\cdot\phi_1\cdot Y)\Tr(\phi_2\phi_3)}$ & $\dfrac{(\beta_1+1)(\beta_2+1)(\beta_3+1)(\sigma+6)}{(n_1+2)(n_1+3)}$ & f, d & \\[6pt]
$uuu$ & $g\,J+\tfrac12(D_3+S)$ & $2(\sigma+4)$ & f, d & \\
\midrule
$sv\bar v$ & $-2g\,J_q$ & $\tfrac14(\sigma+4)(\sigma+6)$ & f & \\
$sv\bar w$ & $-2g\,J_q$ & $\beta_3(\beta_3+1)$ & f & \\
$sw\bar w$ & $-2g\,J_q$ & $(\beta_1+1)(\beta_1+2)$ & f & \\
$tv\bar v$ & $-2g\,J_q$ & $\beta_1(\beta_1+1)$ & f & \\
$tv\bar w$ & $-2g\,J_q$ & $(\beta_2+1)(\beta_2+2)$ & f & \\
$tw\bar w$ & $-2g\,J_q$ & $\tfrac14(\sigma+6)(\sigma+8)$ & f & \\
$uv\bar v$, $uw\bar w$ & $-2g\,J_q$ & $\tfrac12(\beta_1+1)(\sigma+6)$ & f & \\
$uv\bar w$ & $-2g\,J_q$ & $-(\beta_2+1)(\beta_3+1)$ & f & \\
\midrule
$vv\bar f$, $ww\bar f$ & $\tfrac1{\sqrt6}\,g\,K$ & $\tfrac12(\beta_3+1)(\sigma+6)$ & f & \\
$vw\bar f$ & $\tfrac1{\sqrt6}\,g\,K$ & $-(\beta_1+1)(\beta_2+1)$ & f & \\
\midrule
$uf\bar f$ & $g\avg{\phi_{ab}\,\partial_a\chi\,\partial_b\chi'}$ & $\tfrac1{12}$ & f & \\
$sf\bar f$ & $g\avg{(Y\!\cdot\phi\cdot Y)\,\chi\chi'}$ & $\dfrac{(\beta_1+1)(\beta_2+1)(\beta_3+1)(\sigma+6)}{6\,(n_1+1)(n_1+2)}$ & f & \\[6pt]
$tf\bar f$ & $g\avg{(\partial_a\phi_{ab})(\partial_b\chi)\,\chi'}$ & $\dfrac{(\beta_3+1)(\sigma+6)}{24\,(n_1+2)(n_1+3)}$ & f & \\[4pt]
\bottomrule
\end{tabular}
\caption{Cubic couplings $\cG=-6\lambda$ of all scalar towers, as coefficients of the Lagrangian~\eqref{eq:L5}. The factor $g$ is defined in Eq.~\eqref{eq:defg}. The levels $n_i$ are those of the fields in the order of the name of the channel, $\sigma=n_1+n_2+n_3$ and $\beta_i=\tfrac12\sigma-n_i$. The invariants are defined in Eqs.~\eqref{eq:J}, \eqref{eq:DS} and~\eqref{eq:JqK}. In the row $tf\bar f$, $\phi$ is extended off the sphere as a polynomial; with the Kelvin extension used below this invariant would vanish, since that extension is divergence-free. In the row $uf\bar f$, $\partial$ can be replaced by the derivative along the sphere, since $Y_a\phi_{ab}=0$. The fourth column indicates whether the coupling was fitted and derived from Eq.~\eqref{eq:Gfull} at all levels (f, d), or fitted and tested (f). The last column gives the computations in type IIB supergravity with which we compared (Section~\ref{sec:iib}). Channels related by permutation of the fields or by conjugation are not listed; all others vanish by charge conservation.}\label{tab:summary}
\end{table}

The functions $g$ also encode vanishing couplings. Some of their linear factors vanish inside the region allowed by $\SO6$: $g_{sst}$ at $\beta_3=0$ and $\beta_3=1$, $g_{ssu}$ at $\beta_3=0$, $g_{stu}$ at $\beta_2=0$, and in the charged channels, for instance, $g_{sv\bar w}$ at $\beta_3=0$. These zeros are at extremal or super-extremal triples, $\Delta_i\ge\Delta_j+\Delta_k$. For instance $\beta_3=1$ in $sst$ means $n_3=n_1+n_2-2$, i.e.\ $\Delta_3=\Delta_1+\Delta_2$, and $\beta_3=0$ means $\Delta_3=\Delta_1+\Delta_2+2$. In every channel of the form $g\,J$, the level triples with $J\ne0$ and $\Delta_i\ge\Delta_j+\Delta_k$ are exactly the zeros of $g$. The couplings of the charged channels also vanish at the extremal triples, and all other linear factors have a fixed sign in the physical region.

Vanishing couplings of this kind were found in~\cite{Arutyunov:1999en} and discussed in~\cite{DHoker:1999jke,DHoker:2000xhf}. They do not imply vanishing three-point functions: at these triples the AdS integral diverges, and the correlator is obtained by analytic continuation in the dimensions~\cite{DHoker:1999jke}. They complement the zeros proven in~\cite{Duboeuf:2023cth}. There, the triangle rule on the harmonics forbids the couplings with some $\beta_i<0$, whatever the coefficients of the cubic formula; this is the case, for instance, of the extremal couplings of three chiral primaries. The zeros of $g$ lie instead at triples where $J\ne0$, and they depend on the coefficients of Eq.~\eqref{eq:Gfull}.

\subsection{Master formulas}\label{sec:master}

For the neutral towers, the couplings of Table~\ref{tab:summary} follow from a single expression, which we derive from Eq.~\eqref{eq:Gfull}; for the charged towers we find analogous expressions, which are fitted.

For the neutral towers, we first state three properties of the fields. Let $\phi_{ab}(Y)$ be a field of one of the neutral towers. First, the Killing vectors act on it by a number,
\begin{equation}\label{eq:Keigen}
K_{ac}\,\phi_{cb}=e\,\phi_{ab}\,,\qquad e_s=-n\,,\quad e_t=n+4\,,\quad e_u=1\,.
\end{equation}
To see this, note that the part of the operator $\phi_{ab}\mapsto K_{ac}\phi_{cb}$ symmetric in $ab$ is $-\tfrac14[C_2(\mathbf R)-C_2(\mbf{20}')-C_2([n,0,0])]$, where $C_2$ is the $\SO6$ Casimir and $\mathbf R$ the representation of the tower, and the antisymmetric part maps the field to $\mbf{15}\otimes[n,0,0]$, which does not contain $s$, $t$ or $u$. Second, the field of the $u$ tower is transverse,
\begin{equation}\label{eq:uTT}
Y_a\phi_{ab}=0\,,\qquad\partial_a\phi_{ab}=0\,,
\end{equation}
because the Young diagram of $[n-2,2,2]$ has two rows. Third, the fields of $s$ and $t$ are second derivatives of a scalar harmonic. For $s$, $\phi_{ab}=\partial_a\partial_b\mathcal P$ with $\mathcal P$ harmonic of degree $n+2$. For $t$ the same holds if we extend the field off the sphere by $\tilde\phi_{ab}=r^{-2n-4}\phi_{ab}$, with $r^2=Y^aY^a$: then $\tilde\phi_{ab}=\partial_a\partial_b\mathcal P$, where $\mathcal P$ is the so-called Kelvin transform of a harmonic polynomial of degree $n-2$, which is homogeneous of degree $-n-2$. The sphere does not distinguish the two extensions. With these extensions, each field is homogeneous of degree
\begin{equation}\label{eq:ntilde}
\nt_s=n\,,\qquad\nt_t=-n-4\,,\qquad\nt_u=n\,,
\end{equation}
and harmonic, $\partial_a\partial_a\phi_{bc}=0$; for $s$ and $t$, $e=-\nt$.

Inserting Eq.~\eqref{eq:SO6dict} in Eq.~\eqref{eq:Gfull} and using these properties, each term of Eq.~\eqref{eq:Gfull} reduces to the three invariants $J$, $D_3$ and $S$. We find, for any three fields of the neutral towers, the following master formula
\begin{equation}\label{eq:universal}
\cG=\gamma\,J+\tfrac12\,(D_3+S)\,,\qquad\gamma=\Big(\sum_ie_i\Big)^2-2\sum_ie_i^2+\sum_ie_i+2+\Big(\sum_i\nt_i\Big)\Big(\sum_ie_i\Big)-\sum_i\nt_ie_i\,.
\end{equation}
The level dependence enters only through $e_i$ and $\nt_i$, polynomially. The derivation is given in Appendix~\ref{app:universal}; in brief, the $XX$ term gives $G_{XX}=4J$, since on the $\mbf{20}'$ the cubic term of Eq.~\eqref{eq:Vsugra} is $-4\Tr\phi^3$; in $G_{X\cT}$, Eq.~\eqref{eq:Keigen} turns each term into a multiple of $J$, and the third term vanishes; in $G_{\cT\cT}$, the term with two $\cT$'s on the same field gives $J$ and $D_3$ after the $K$'s are moved with Eq.~\eqref{eq:Keigen} and integrated by parts; the term with $P_\Sigma P_\Delta P_\Gamma$ and two $\cT$'s on different fields vanishes; and the last term gives $S$.

For specific towers, the invariants $D_3$ and $S$ can be computed in terms of $J$ using Eq.~\eqref{eq:uTT} and the fact that the fields $s$ and $t$ are Hessians of harmonic functions, together with integration by parts on the sphere. This gives all the neutral rows of Table~\ref{tab:summary}.

If at least two fields are of type $s$ or $t$, the coupling is proportional to $J$, and $\cG=gJ$ with only two functions,
\begin{equation}\label{eq:gtwo}
g=\tfrac14\,(\tilde\sigma+2)(\tilde\sigma+4)\quad(\text{three fields }s,t)\,,\qquad g=\tfrac14\,(\nt_1+\nt_2-n_3)(\nt_1+\nt_2+n_3+4)\quad(\phi_3\in u)\,,
\end{equation}
where $\tilde\sigma=\nt_1+\nt_2+\nt_3$. With Eq.~\eqref{eq:ntilde} these reproduce the rows $sss$ to $ttu$ of Table~\ref{tab:summary}. In particular $s$ and $t$ enter the functions $g$ only through $\nt$, which explains why $g_{sss}$ and $g_{ttt}$, or $g_{ssu}$ and $g_{ttu}$, are the same function of shifted levels.

When two or three fields are of type $u$, $\SO6$ allows several invariants: up to three for $suu$ and $tuu$, and up to fifteen for $uuu$. For $suu$ and $tuu$, all terms except one part of $S$ cancel, and $\cG=\tfrac12\,S_1$, where $S_1$ is the term of $S$ with the $s$ or $t$ field in the first position. Since this field is the Hessian of a scalar harmonic, $S_1$ reduces to an integral of three scalar harmonics. With $\phi_1$ the $s$ or $t$ field, this gives
\begin{equation}\label{eq:xuu}
\cG(N,u,u)=\frac{(\beta_1+1)(\beta_2+1)(\beta_3+1)(\sigma+6)}{(n_1+2)(n_1+2+\eta_N)}\,\avg{(Y\!\cdot\phi_1\cdot Y)\,\Tr(\phi_2\phi_3)}\,,\qquad\eta_s=-1,\ \eta_t=+1\,,
\end{equation}
where $Y\!\cdot\phi\cdot Y=Y^a\phi_{ab}Y^b$. The coupling is thus proportional to a single invariant. Up to a factor 2, the numerator of the prefactor is the square of the area of a triangle with sides $n_i+2$, given by Heron's formula: its semi-perimeter is $p=\tfrac12(\sigma+6)$, and $p-(n_i+2)=\beta_i+1$. For $uuu$, $e_i=1$ and $\nt_i=n_i$, and Eq.~\eqref{eq:universal} reduces to
\begin{equation}\label{eq:uuu}
\cG_{uuu}=2(\sigma+4)\,J+\tfrac12\,D_3+\tfrac12\,S\,.
\end{equation}
Unlike the functions $g$ of the other neutral channels, the coefficient $2(\sigma+4)$ of $J$ is linear in the levels. The eigenvalue $e_u=1$ does not depend on the level, because the field of the $u$ tower is transverse, so that in $\gamma$ the terms quadratic in $e$ are constants and those in $\nt\,e$ are linear; for $s$ and $t$, $e=-\nt$ makes them quadratic.

Although $\SO6$ allows up to fifteen invariants, the coupling involves only the three contractions $J$, $D_3$ and $S$. This is also what made it possible to fit $\cG_{uuu}$ to the computed couplings (Section~\ref{sec:extraction}). At generic levels, eleven of the fifteen invariants contain no $\varepsilon$ tensor, and only these can appear, since $\varepsilon$ does not enter the local form~\eqref{eq:pointwise} of the couplings of neutral fields. This form has moreover at most two derivatives: on the fields of the $u$ tower, $J$ and the contractions with two derivatives span a three-dimensional space at the level triples of the fit, and $\cG$ lies in it (Appendix~\ref{app:data}). The fit therefore had only three coefficients to fix at each level triple. The comparison of Section~\ref{sec:scft} keeps all fifteen structures, including those with $\varepsilon$, and confirms independently that the coupling lies in this subspace.

For the charged towers, the two-form $B_{ab}=Y_c\omega_{cab}$ of the towers $v$ and $w$ behaves like a field of the $u$ tower: it satisfies $K_{ac}B_{cb}=B_{ab}$, $Y_aB_{ab}=0$ and $\partial_aB_{ab}=0$. As for $t$, the three-form of the $w$ tower is closed and coclosed once extended by the Kelvin transform, which gives it the extended degree $\nt_w=-n-4$. We use the degree $m=\nt+1$ of $B$,
\begin{equation}\label{eq:m}
m_v=n+1\,,\qquad m_w=-n-3\,.
\end{equation}
With these variables the twelve channels with a three-form (ten distinct formulas) are given by the same functions as the neutral ones, with $B$ in place of a neutral field:
\begin{equation}\label{eq:chargedunified}
\begin{gathered}
\cG(N,q,\bar q')=2\,g\,\avg{\Tr(\phi BB')}\,,\qquad g=\begin{cases}\tfrac14(\nt_N+m+m'+2)(\nt_N+m+m'+4)\,,& N=s,t\,,\\ \tfrac14(m+m'-n_N)(m+m'+n_N+4)\,,& N=u\,,\end{cases}\\
\sqrt6\,\cG(q,q',\bar f)=g\,\avg{\Tr(B^TB')\,\chi}\,,\qquad g=\tfrac14(m+m'-n_f)(m+m'+n_f+4)\,.
\end{gathered}
\end{equation}
The first line is Eq.~\eqref{eq:gtwo} for three closed fields or two closed fields and a $u$; the second is the $ssu$ function, with $\chi$ in the role of $u$. In this sense $v$ and $w$ are the charged analogues of $s$ and $t$. These functions $g$ are those of Table~\ref{tab:summary}.

The analogy fixes the dependence on the levels, but not the overall constant. Since $\Tr(\phi BB')=-J_q$, the first line reads $\cG=-2\,g\,J_q$, while the neutral couplings are $\cG=g\,J$. No bosonic symmetry relates the $\mbf{20}'$ to the $\mbf{10}$, so the analogy alone does not predict the relative factor $-2$; supersymmetry does, and it is recovered in Section~\ref{sec:scft}. Nor is it a convention: it is what the couplings computed from Eq.~\eqref{eq:Gfull} give with the normalisations~\eqref{eq:normfields}, in which $\phi$ and $B$ have the same norm.

For all charged channels there is also an analogue of Eq.~\eqref{eq:universal}: a single expression with a fixed set of contractions, and coefficients that are polynomials in the extended degrees. For the channels with two fields of the towers $f_\pm$,
\begin{equation}\label{eq:univhff}
\begin{aligned}\cG(N,f,\bar f)&{}=\tfrac1{12}\avg{\phi_{ab}\nabla_a\chi\nabla_b\chi'}+\gamma_f\avg{(Y\!\cdot\phi\cdot Y)\chi\chi'}\,,\\ \gamma_f&{}=-\tfrac1{24}(\nt_1-n_2-n_3+2)(\nt_1+n_2+n_3+6)-\tfrac1{12}n_2n_3\,,\end{aligned}
\end{equation}
where $\nabla_a=\partial_a-Y_a\,Y\!\cdot\partial$ is the derivative along the sphere. For $N=u$ the second term vanishes, and Eq.~\eqref{eq:univhff} is the row $uf\bar f$ of Table~\ref{tab:summary}. For the channels with two three-forms,
\begin{equation}\label{eq:univhqq}
\begin{aligned}
\cG(N,q,\bar q')={}&\tfrac12(\nt_1-m-m')(\nt_1+m+m'+4)\avg{\phi_{ab}B_{ac}B'_{bc}}\\
&{}+\tfrac14(\nt_1-m-m'+2)(\nt_1+m+m'+6)\avg{(Y\!\cdot\phi\cdot Y)\,B_{cd}B'_{cd}}\\
&{}-2\avg{\phi_{ab}Y_bY_e\,\partial_cB_{ad}\,\partial_cB'_{de}}+\tfrac12\avg{\phi_{ab}Y_b\big[\partial_aB_{cd}\,(Y\!\cdot\partial B'_{cd})+(Y\!\cdot\partial B_{cd})\,\partial_aB'_{cd}\big]}\,,
\end{aligned}
\end{equation}
where the derivatives act on the extended fields, so that $Y\!\cdot\partial B=m\,B$. Unlike those of the neutral towers, these expressions are not derived from Eq.~\eqref{eq:Gfull}: Eq.~\eqref{eq:chargedunified} rewrites the fitted couplings of Table~\ref{tab:summary}, while Eqs.~\eqref{eq:univhff} and~\eqref{eq:univhqq} were fitted to all computed couplings of each type at once, with $n_i\le5$ and $n_i\le6$ respectively (and, for Eq.~\eqref{eq:univhqq}, eight triples at level~7). Their coefficients are uniquely determined by the data, and they predict without change the other control couplings at levels $7$ and $8$; Eqs.~\eqref{eq:chargedunified} and~\eqref{eq:univhff} also predict couplings at levels $9$ and $10$ in all fifteen charged channels (Appendix~\ref{app:data}).

Together with Eq.~\eqref{eq:universal}, these expressions give the cubic coupling of any three scalar fields of AdS$_5\times S^5$ as the sphere integral of a local expression in the fields, with at most two derivatives and coefficients polynomial in the levels. By contrast, some rows of Table~\ref{tab:summary}, such as $suu$, $tuu$, $sf\bar f$ and $tf\bar f$, have denominators, because they are written with a single invariant.

\subsection{Comparison with type IIB supergravity}\label{sec:iib}
The couplings $sss$~\cite{Lee:1998bxa}, $sst$, $ssu$~\cite{Arutyunov:1999en}, and $sss$, $sst$, $stt$, $ttt$~\cite{Bastianelli:1999vm} were computed from type IIB supergravity in ten dimensions. To compare, we use canonically normalised fields, for which the result does not depend on the normalisation of the harmonics. On the ExFT side the kinetic term~\eqref{eq:L5} of a field $\phi$ is $-\tfrac1{24}\nu(\partial\phi)^2$ with $\nu=\sum_{\alpha,\Sigma}(\phi^{\alpha\Sigma})^2$; on the side of~\cite{Arutyunov:1999en} the kinetic coefficients are given there. The fields of~\cite{Lee:1998bxa,Arutyunov:1999en,Bastianelli:1999vm} are obtained from ours by $\SO6$-equivariant maps,
\begin{equation}
s:\ \mathcal P=\frac{Y\!\cdot\phi\cdot Y}{(n+2)(n+1)}\,,\qquad t:\ Q=\partial_a\partial_b\phi_{ab}\,,\qquad u:\ T=\Pi^\perp\phi\Pi^\perp+\tfrac15\,\Pi^\perp\,(Y\!\cdot\phi\cdot Y)\,,
\end{equation}
with $\Pi^\perp_{ab}=\delta_{ab}-Y_aY_b$. We compare $\hat\lambda=\lambda/\sqrt{\nu_1\nu_2\nu_3}$, with $\lambda=-\cG/6$ the coefficient of the potential (Section~\ref{sec:cubic}), with $\hat g=g/\sqrt{\kappa_1\kappa_2\kappa_3}$, where $g$ is the symmetric trilinear coefficient of the cubic term in the Lagrangian of~\cite{Arutyunov:1999en} and $\kappa_i$ are its kinetic coefficients, normalised as $-\tfrac12\kappa(\partial x)^2$. The signs of the fields are fixed on both sides by the maps above.

We compared $sst$ and $ssu$ with~\cite{Arutyunov:1999en} at all the level triples of Table~\ref{tab:dataJ}. Using Table~\ref{tab:summary}, the norms of the fields and $J$ only, we also compared them at all level triples with an $\SO6$ invariant and largest level $6$ or $7$. Wherever the couplings do not vanish, the ratio $\hat\lambda/\hat g$ is the same constant, $-12^{-3/2}$. Where there is no invariant, or where $J\ne0$ but the function $g$ vanishes, the coupling of~\cite{Arutyunov:1999en} vanishes too; the second case tests the zeros of the functions $g$. The numbers of triples are given in Appendix~\ref{app:data}.

The factor $12^{3/2}$ is the change to canonical normalisation, since the field $\phi\sqrt{\nu/12}$ has a canonical kinetic term. The sign comes from the fact that $\lambda$ is a coefficient of the potential, which enters the Lagrangian with a minus sign, while $g$ is a coefficient of the Lagrangian. With the overall factors of both actions set to one, the two computations therefore agree, including sign and normalisation. For $sss$ the level dependence also agrees with~\cite{Lee:1998bxa}.

The couplings of~\cite{Bastianelli:1999vm} are obtained from an action that treats AdS$_5\times S^5$, AdS$_4\times S^7$ and AdS$_7\times S^4$ together. Their fields $s$ and $t$ are those of~\cite{Arutyunov:1999en} up to constant factors: the kinetic coefficients of both towers and the coupling $sst$ differ from those of~\cite{Arutyunov:1999en} by factors that cancel in $\hat g$. We compared their four couplings with ours at all level triples with an $\SO6$ invariant and $n_i\le6$ ($n_i\le4$ for $sst$). Wherever they do not vanish, the ratio $\hat\lambda/\hat g$ is again $-12^{-3/2}$. This tests on the IIB side the absolute normalisation of $sss$, which is also tested by the comparison with $\mathcal N=4$ super Yang--Mills theory in Section~\ref{sec:scft}, and the sign of $ttt$, since the sign of $t$ is fixed by $sst$.

The comparison also explains the factors of the ten-dimensional results. For example the coupling $sst$ of~\cite{Arutyunov:1999en} contains $\tilde\beta_3(\tilde\beta_3-1)\cdots(\tilde\beta_3-4)$, where $\tilde\beta_3=\beta_3+3$ is the variable used there. The last two factors are $g_{sst}$, and the first three vanish where $J$ vanishes.

\section{Comparison with \texorpdfstring{$\mathcal N=4$}{N=4} super Yang--Mills theory}\label{sec:scft}
In this section we test the couplings of Section~\ref{sec:s5} against $\mathcal N=4$ super Yang--Mills theory at large $N$ and strong coupling. We do not present the reconstruction as new: all its ingredients were available, and the expansion of the three-point functions in components had already been carried out in part~\cite{Howe:1998zi,Heslop:2001gp}; superspace three-point functions of half-BPS operators were also analysed in~\cite{Eden:2001wg,Dolan:2001tt}. We use the reconstruction as an independent test of our couplings. It uses three inputs: the three-point function of half-BPS multiplets in analytic superspace~\cite{Howe:1998zi,Heslop:2001gp}, the value of its constant at large $N$~\cite{Lee:1998bxa}, and the relation between cubic vertices and three-point coefficients~\cite{Freedman:1998tz}. It does not use ExFT or the direct evaluation, except for two sign conventions fixed with the couplings $sss$ and $sst$ (Section~\ref{sec:scftresults}). All computations are exact, with the levels kept symbolic; they were done in Sympy~\cite{10.7717/peerj-cs.103} with the help of a ChatGPT 6 Astra agent. The details needed to reproduce them are given in Appendix~\ref{app:scft}.

\subsection{Superconformal multiplets}
The fields of level $n$ form one half-BPS multiplet, whose superconformal primary is the field of the tower $s$, dual to a chiral primary operator of dimension $p=n+2$ in the representation $[0,p,0]$ of $\SU4$. The other towers of Table~\ref{tab:towers} contain superconformal descendants of this operator which are conformal primaries and Lorentz scalars.

We use the analytic superspace of~\cite{Howe:1998zi}. A point of it is a $(2|2)\times(2|2)$ supermatrix
\begin{equation}
X=\begin{pmatrix}x^{\alpha\dot\alpha}&\Theta^{\alpha a'}\\ \Pi^{a\dot\alpha}&y^{aa'}\end{pmatrix},
\end{equation}
where $x$ are the coordinates of Minkowski space written as a $2\times2$ matrix, $y$ are four internal coordinates on a coset of $\SU4$, and $\Theta$, $\Pi$ are eight Grassmann coordinates. The half-BPS multiplet is a single superfield $\mathbb O_p(X)$, a polynomial of degree $p$ in $y$. Its two- and three-point functions are
\begin{equation}\label{eq:super3pt}
\langle\mathbb O_p(1)\,\mathbb O_p(2)\rangle=\mathsf g_{12}^{\,p}\,,\qquad\langle\mathbb O_{p_1}(1)\,\mathbb O_{p_2}(2)\,\mathbb O_{p_3}(3)\rangle=C_{p_1p_2p_3}\,\mathsf g_{12}^{\,\beta_3+1}\mathsf g_{23}^{\,\beta_1+1}\mathsf g_{13}^{\,\beta_2+1}\,,
\end{equation}
where $\beta_i$ are the variables of Section~\ref{sec:explicit} and
\begin{equation}\label{eq:gij}
\mathsf g_{ij}=\frac{\det\big(y_{ij}-\Pi_{ij}\,x_{ij}^{-1}\,\Theta_{ij}\big)}{\det x_{ij}}
\end{equation}
is the superconformal propagator, with $x_{ij}=x_i-x_j$, $y_{ij}=y_i-y_j$, $\Theta_{ij}=\Theta_i-\Theta_j$ and $\Pi_{ij}=\Pi_i-\Pi_j$. Since there are no nilpotent superconformal invariants of three points~\cite{Eden:1999gh,Heslop:2001gp}, Eq.~\eqref{eq:super3pt} fixes the three-point functions of all the components in terms of the single constant $C_{p_1p_2p_3}$. At large $N$~\cite{Lee:1998bxa}
\begin{equation}
C_{p_1p_2p_3}=\frac{\sqrt{p_1p_2p_3}}{N}\,,
\end{equation}
and this value is not renormalised~\cite{DHoker:1998vkc,Baggio:2012rr}.

The internal coordinates are related to $\SO6$ by the null vector
\begin{equation}\label{eq:Zy}
Z(y)=\tfrac1{\sqrt2}\big(1+\det y,\ i(1-\det y),\ y^{11}-y^{22},\ i(y^{11}+y^{22}),\ y^{12}+y^{21},\ i(y^{12}-y^{21})\big)\,,
\end{equation}
which satisfies $Z\cdot Z=0$ and $Z(y_i)\cdot Z(y_j)=\det y_{ij}$, with the bilinear product of $\mathbb C^6$. At $\Theta=\Pi=0$, the propagator~\eqref{eq:gij} is therefore $(Z_i\cdot Z_j)/\det x_{ij}$, and $\mathbb O_p$ reduces to the chiral primary $Z_{a_1}\cdots Z_{a_p}\,\mathcal O^{a_1\dots a_p}$.

The scalar conformal primaries sit at definite orders in $\Theta$ and $\Pi$, listed in Table~\ref{tab:components}; the $\SO2$ charge of Table~\ref{tab:towers} is half the difference between the two orders. The towers $u$, $w_\pm$ and $t$ start at $p=4$, since their norms $N_I(p)$ in Table~\ref{tab:components} vanish at $p=3$, where the multiplet shortens.
\begin{table}[t]
\centering
\begin{tabular}{@{}c|c|c|c@{}}
\toprule
tower & order in $(\Theta,\Pi)$ & $\Delta$ & $N_I(p)$\\
\midrule
$s$ & $(0,0)$ & $p$ & $1$\\
$v_+$, $v_-$ & $(2,0)$, $(0,2)$ & $p+1$ & $p(p-1)$\\
$f_+$, $f_-$ & $(4,0)$, $(0,4)$ & $p+2$ & $p^2(p^2-1)$\\
$u$ & $(2,2)$ & $p+2$ & $p^2(p-3)(p+1)$\\
$w_+$, $w_-$ & $(4,2)$, $(2,4)$ & $p+3$ & $p(p-3)(p-2)(p+1)^2(p+2)$\\
$t$ & $(4,4)$ & $p+4$ & $(p-3)(p-2)^2(p-1)(p+1)(p+2)^2(p+3)$\\
\bottomrule
\end{tabular}
\caption{Scalar conformal primaries in the multiplet $\mathbb O_p$, with $p=n+2$. The second column gives the order of the leading term in the Grassmann coordinates, and the last column the norm of the two-point function of $\mathscr D_I\mathbb O_p$.}
\label{tab:components}
\end{table}

\subsection{Projectors onto conformal primaries}
A component of $\mathbb O_p$ of order $(r,s)$ in $(\Theta,\Pi)$ is not a conformal primary: it contains space-time derivatives of components of lower order. We extract the primary with a differential operator $\mathscr D_I$ acting at $x=y=0$, followed by $\Theta=\Pi=0$. We impose that $\mathscr D_I$ annihilates the action of the special conformal generators, which expresses conformal primarity, and of the internal lowering generators, which selects the internal highest weight. The explicit form of these generators is given in Appendix~\ref{app:scft}. We also impose the internal $\SU2\times\SU2$ weights and that the result is a Lorentz scalar. The corrections to the leading term have orders $(\partial_x,\partial_y,\Theta,\Pi)=(k,k,r-k,s-k)$ with $0\le k\le\min(r,s)$, so the problem is finite for every $p$. The space of such operators has dimension $3$ for $u$ and $w_\pm$ and $6$ for $t$, and the Ward identities leave in each case a one-dimensional kernel, which fixes $\mathscr D_I$ up to normalisation; we normalise its leading coefficient to one. The fields $s$, $v_\pm$ and $f_\pm$ need no correction.

The solution is compact. Let
\begin{equation}\label{eq:Aop}
\mathsf A=\Theta^{\alpha a'}\Pi^{a\dot\alpha}\,\partial_{x^{\alpha\dot\alpha}}\partial_{y^{aa'}}\,,
\end{equation}
where the Grassmann coordinates multiply from the left and the derivatives act on the superfield, not on the Grassmann factors. Let $\mathsf B_x$ and $\mathsf B_y$ be the two operators, quartic in the Grassmann coordinates,
\begin{equation}\label{eq:Bop}
\begin{aligned}
\mathsf B_x&=(\det\partial_x)\,\epsilon_{\alpha\beta}\epsilon_{\dot\alpha\dot\beta}\,\Theta^{\alpha a'}\Theta^{\beta b'}\Pi^{a\dot\alpha}\Pi^{b\dot\beta}\,\partial_{y^{aa'}}\partial_{y^{bb'}}\,,\\
\mathsf B_y&=(\det\partial_y)\,\epsilon_{ab}\epsilon_{a'b'}\,\Theta^{\alpha a'}\Theta^{\beta b'}\Pi^{a\dot\alpha}\Pi^{b\dot\beta}\,\partial_{x^{\alpha\dot\alpha}}\partial_{x^{\beta\dot\beta}}\,,
\end{aligned}
\end{equation}
with $\det\partial_x=\partial_{x^{1\dot1}}\partial_{x^{2\dot2}}-\partial_{x^{1\dot2}}\partial_{x^{2\dot1}}$, similarly for $y$, and $\epsilon_{12}=1$. Only their sum is a power of $\mathsf A$, $\mathsf A^2=-\tfrac12(\mathsf B_x+\mathsf B_y)$; separately they are new operators. Finally, let $\mathscr E_I$ take the coefficient of the Lorentz-scalar Grassmann monomial of order $(r,s)$, after the substitutions of Appendix~\ref{app:scft}, which introduce internal polarisations for $u$ and $w_\pm$. Then
\begin{equation}\label{eq:projectors}
\begin{aligned}
\mathscr D_u&=\mathscr E_u\Big[1+\frac{\mathsf A}{p-2}+\frac{\mathsf A^2}{2(p-2)(p-1)}\Big]\,,\\
\mathscr D_{w_\pm}&=\mathscr E_{w_\pm}\Big[1+\frac{\mathsf A}{p-1}+\frac{\mathsf A^2}{2p(p-1)}\Big]\,,\\
\mathscr D_t&=\mathscr E_t\Big[1+\frac{\mathsf A}{p}-\frac{\mathsf B_x}{4p(p+1)}-\frac{\mathsf B_y}{4p(p-1)}+\frac{\mathsf A^3}{6p(p-1)(p+1)}+\frac{\mathsf A^4}{24p^2(p-1)(p+1)}\Big]\,.
\end{aligned}
\end{equation}
The two-point functions of $\mathscr D_I\mathbb O_p$, computed with the projectors at both points and $p$ symbolic, give the norms $N_I(p)$ of Table~\ref{tab:components}. The mixed two-point functions, such as $\langle t\,s\rangle$ or $\langle w_+v_-\rangle$, vanish.

\subsection{From correlators to couplings}
To compare with gravity, we realise each conformal primary on the harmonics of Section~\ref{sec:extraction}. The field $s$ of level $n$ with polarisation $Z$ is $\phi_{ab}=Z_aZ_b\,(Z\cdot Y)^n$. The other towers are built in the same way from $Z$ and from the derivatives of $Z(y)$ along $y$; the representatives $\Phi_I$ of all towers are listed in Appendix~\ref{app:scft}. Each representative has a norm $\mathfrak h_I(n)$ in the normalisation~\eqref{eq:normfields}, also given there, and we identify
\begin{equation}\label{eq:dictionary}
\frac{\Phi_I}{\sqrt{\mathfrak h_I(n)}}\ \longleftrightarrow\ \frac{\mathscr D_I\mathbb O_p}{\sqrt{N_I(p)}}\,.
\end{equation}
The two sides have the same two-point function, so no normalisation is left free. The representatives span the irreducible representations when the polarisations vary, so the identification fixes the three-point functions of all states.

The three-point function of three conformal primaries is then
\begin{equation}\label{eq:cft3pt}
\langle\mathcal O(\Phi_{I_1})\,\mathcal O(\Phi_{I_2})\,\mathcal O(\Phi_{I_3})\rangle=C_{p_1p_2p_3}\prod_{i=1}^3\sqrt{\frac{\mathfrak h_{I_i}(n_i)}{N_{I_i}(p_i)}}\;\mathscr D^{(1)}_{I_1}\mathscr D^{(2)}_{I_2}\mathscr D^{(3)}_{I_3}\big(\mathsf g_{12}^{\,\beta_3+1}\mathsf g_{23}^{\,\beta_1+1}\mathsf g_{13}^{\,\beta_2+1}\big)\,.
\end{equation}
We evaluate it in the frame $x_1=y_1=0$, $x_2=y_2=\mathbf 1$, $x_3=2\cdot\mathbf 1$, $y_3=3\cdot\mathbf 1$, keeping the exponents $\beta_i+1$ symbolic, which takes a finite number of operations whatever the levels. The Grassmann algebra is expanded exactly, and the result is a rational function of the levels times the polarisations.

We then write it in terms of the invariants $J$, $D_3$, $S$, $J_q$, $K$ and those of $f\bar f$, evaluated on the same representatives at symbolic levels (Appendix~\ref{app:scft}), and require equality as polynomials in the polarisations. In $D_3$ the field $t$ is extended by the Kelvin transform, as in Section~\ref{sec:master}; in the invariant of $t\,f\,\bar f$ in Table~\ref{tab:summary} it is extended as a polynomial. When several structures exist, the equality is required as an identity between the invariant tensors, not on particular states.

To impose this identity, we count the structures: in the frame above the stabiliser of the internal points is $\SO3$, and counting its invariants gives three independent structures for $suu$, $tuu$, $uv\bar v$, $uv\bar w$, $uw\bar w$, and fifteen for $uuu$. We used sets of polarisations of full rank, so that no structure, including those with an $\epsilon$ tensor, is assumed to vanish; in particular, this comparison does not use the restriction to three structures made in the fit of $uuu$ (Section~\ref{sec:master}).

On the gravity side, a cubic vertex $\cG$ between canonically normalised scalars gives the normalised three-point coefficient $C=\mathcal W(\Delta_1,\Delta_2,\Delta_3)\,\cG/\sqrt{\mathfrak A}$~\cite{Freedman:1998tz}, with $\mathfrak A=1/(16\pi G_5)=N^2/(8\pi^2)$ the overall factor of the action, and
\begin{equation}
\mathcal W=\frac{\sqrt{(\Delta_1-1)(\Delta_2-1)(\Delta_3-1)}}{4\sqrt2\,\pi}\,\frac{\Gamma\big(\tfrac12(\Delta_1+\Delta_2+\Delta_3-4)\big)\prod_i\Gamma(\delta_i)}{\prod_i\Gamma(\Delta_i)}\,,
\end{equation}
with $\delta_i=\tfrac12(\Delta_j+\Delta_k-\Delta_i)$. Here the two-point functions are normalised with the factor $(2\Delta-4)$ of~\cite{Freedman:1998tz}, which is valid for $\Delta>2$, and the same factor multiplies every $\SO6$ structure of a given triple. We invert this relation in the domain $\Delta_i>2$, $\delta_i>0$, where the AdS integral converges, and continue the result in the levels. The dependence on $N$ cancels, and the change to canonical normalisation brings the factor $12^{3/2}$ of Section~\ref{sec:iib}; no factor is adjusted channel by channel.

\subsection{Results}\label{sec:scftresults}
This reconstruction gives the couplings of all scalar towers, in 25 families of channels up to permutations and conjugation. Twenty-three families were obtained by a direct expansion of Eq.~\eqref{eq:cft3pt}. For $ttu$ and $ttt$, which involve 20 and 24 Grassmann coordinates, we used instead an intertwining relation, explained in Appendix~\ref{app:scft}, which relates the three-point coefficients with one $t$ to those with one $s$ at negative weight. We checked this relation against the direct extractions of $stt$, $tf\bar f$ and $stu$, which it reproduces exactly.

The two-point functions fix each representative only up to a sign, for a real tower, or a phase, for a complex pair, and five of the 25 signs of the couplings are therefore conventions (Appendix~\ref{app:scft}). Two of them were fixed with the gravity side: the sign of $s$ by $sss$, and the sign of $t$ by $sst$. The other three follow from choices made before any comparison and independent of the levels. The comparison thus tests the 25 couplings up to sign as functions of the levels, the modulus of $sss$ included, and 20 relations between their signs.

All 25 families coincide with the couplings of Section~\ref{sec:s5}, as functions of the levels. For $sss$ the reconstruction gives $\cG=\tfrac14(\sigma+2)(\sigma+4)J$, which is the row $sss$ of Table~\ref{tab:summary}, including its normalisation. For the neutral towers, the reconstructed couplings take the form
\begin{equation}
\cG=\Big[\tilde\sigma(e_1+e_2+e_3-1)+2(e_1e_2+e_2e_3+e_3e_1)+2\Big]J+\tfrac12(D_3+S)\,,
\end{equation}
which is equivalent to Eq.~\eqref{eq:universal}: the two expressions differ by $\sum_i(e_i^2+\nt_ie_i-e_i-\nt_i)\,J$, which vanishes since $e_i=-\nt_i$ for $s$ and $t$ and $e_i=1$ for $u$. For the charged towers, the reconstructed couplings are those of Table~\ref{tab:summary}. For the channels $suu$, $tuu$, $uuu$ and the $u$ channels with $v$ and $w$, where several invariants exist, the agreement holds as an identity between tensors, not only on particular states. We also made an independent numerical test, which uses neither the analytic reconstruction nor the sign conventions above, at levels $n_i\le2$ (Appendix~\ref{app:scft}).

The charged couplings of Table~\ref{tab:summary} were fitted to couplings with $n_i\le6$ and tested on couplings at levels $7$ and $8$; they coincide with the superconformal prediction at all levels. The general formulas of Section~\ref{sec:master}, which contain them, were also tested on couplings at levels $9$ and $10$. This tests Eq.~\eqref{eq:Gfull} on the charged couplings we computed, up to level ten, well beyond the levels at which we compared it with the direct evaluation, but it does not show that Eq.~\eqref{eq:Gfull} gives them at higher levels. It also confirms the normalisations~\eqref{eq:normfields} and the convention for $\lambda$ with complex fields, since the comparison involves the canonically normalised couplings.

The comparison has one limitation: the relation between vertices and three-point coefficients is used for $\Delta_i>2$ and $\delta_i>0$. At extremal and super-extremal triples, and for the field $s$ at level 0, which has $\Delta=2$, the comparison is between the expressions continued in the levels. It does not address boundary terms, the normalisation of two-point functions at $\Delta=2$, or the mixing of single-trace with multi-trace operators~\cite{DHoker:1999jke,Skenderis:2006uy}.

\section{Conclusion}\label{sec:concl}

We determined the scalar cubic formula of $\En6$ ExFT, Eq.~\eqref{eq:Gfull}, from a direct numerical evaluation of the potential around four vacua of $\SO6$ gauged supergravity. It replaces the formula of~\cite{Duboeuf:2023cth} (Appendix~\ref{app:oldformula}). On AdS$_5\times S^5$ we obtained from it the cubic couplings of all towers of scalar fields, collected in Table~\ref{tab:summary}. For the neutral towers they were fitted, like the charged ones, and derived from Eq.~\eqref{eq:Gfull} at all levels. For the charged towers they are fitted to couplings with $n_i\le6$ and tested, without refit, on couplings at levels 7 and 8. Guided by these results, we found general expressions, Eqs.~\eqref{eq:universal}, \eqref{eq:chargedunified}, \eqref{eq:univhff} and~\eqref{eq:univhqq}, in which the towers $v$ and $w$ appear as charged analogues of $s$ and $t$.

On AdS$_5\times S^5$ superconformal symmetry fixes all these couplings in terms of the coupling of three chiral primaries. Our reconstruction from the three-point functions of $\mathcal N=4$ super Yang--Mills theory gives all 25 families of scalar channels and agrees with our formulas at all levels. For the neutral towers this tests Eq.~\eqref{eq:Gfull} on $S^5$ at all levels, and for the charged towers on the couplings we computed, up to level ten. Our couplings also agree, including sign and normalisation, with those computed in type IIB supergravity for $sss$, $sst$, $ssu$, $stt$ and $ttt$~\cite{Lee:1998bxa,Arutyunov:1999en,Bastianelli:1999vm}.

\section*{Code and data availability}
The code of the direct evaluation, of the reduction on $S^5$ and of the superconformal reconstruction, and the data of Appendix~\ref{app:data}, are available at\\ \url{https://github.com/BastD/exft-E6-cubic-public}.

\section*{Acknowledgements and AI Disclosure}
The author thanks Henning Samtleben, Axel Kleinschmidt, Mattia Cesaro and Camille Eloy for useful discussions. The work of BD is supported by a Humboldt Research Fellowship of the Alexander von Humboldt Foundation.

\textit{Use of AI tools.} BD used Claude Opus~5.5 (Anthropic) through Claude Code, to write the code and to draft and edit the text. The author reviewed all code, outputs and text, and takes full responsibility for the content. An agent based on ChatGPT~6 Astra (OpenAI) wrote, under the supervision of the author, the Sympy code of the superconformal reconstruction of Section~\ref{sec:scft} and Appendix~\ref{app:scft}, starting from~\cite{Howe:1998zi,Heslop:2001gp} and from the conventions of Section~\ref{sec:s5}; of our couplings, only $sss$ and $sst$ were among its inputs.
\appendix
\section{The four-term form of \texorpdfstring{$G_{XX}$}{GXX}}\label{app:GXX}
The cubic term of the supergravity potential reduces to the four terms of Eq.~\eqref{eq:GXX4} as follows. As in the main text we work in the frame where the background is $M_0=\delta$, and we write $(X_{\uM})_{\uN}{}^{\uK}=X_{\uM \uN}{}^{\uK}$ for the embedding tensor as a set of 27 matrices. The matrix $P$ is a combination of the non-compact generators, so it is symmetric, $P^T=P$, and traceless. No such property holds for $X_{\uM}$. Since $c^{\Sigma\Delta\Gamma}$ is symmetric, it suffices to find $V_3(P)$ for three equal matrices; the trilinear form follows by polarisation.

\subsection{The exponential series}
Inserting $M=e^{\xi P}$, $M^{-1}=e^{-\xi P}$ into Eq.~\eqref{eq:Vsugra} and keeping the terms of order $\xi^3$ gives
\begin{equation}\label{eq:expseries}
V_3=-\tfrac16\,X_{\uM \uK}{}^{\uQ}X_{\uN \uQ}{}^{\uK}\,(P^3)_{\uM \uN}+\tfrac15\sum_{i+j+k=3}\frac{(-1)^{i+j}}{i!\,j!\,k!}\,X_{\uM \uN}{}^{\uK}X_{\uL \uQ}{}^{\uR}\,(P^i)_{\uM \uL}(P^j)_{\uN \uQ}(P^k)_{\uK \uR}\,.
\end{equation}
Several of these terms are equal, either after a relabelling or after a transposition, using $(P^iP^j)^T=P^jP^i$. Once this is taken into account, eleven distinct structures remain:
\begin{equation}
\begin{aligned}
s_1&=\Tr(X_{\uM}^TX_{\uM}P^3)\,,&s_2&=\Tr(X_{\uM}X_{\uM}^TP^3)\,,&s_3&=\Tr(X_{\uM}^TPX_{\uM}P^2)\,,\\
s_4&=\Tr(X_{\uM}^TP^2X_{\uM}P)\,,&s_5&=\Tr(X_{\uM}X_{\uL}^T)(P^3)_{\uM \uL}\,,&s_6&=\Tr(X_{\uM}^TX_{\uL}P^2)P_{\uM \uL}\,,\\
s_7&=\Tr(X_{\uM}^TX_{\uL}P)(P^2)_{\uM \uL}\,,&s_8&=\Tr(X_{\uM}X_{\uL})(P^3)_{\uM \uL}\,,&s_9&=\Tr(X_{\uM}^TP^2X_{\uL})P_{\uM \uL}\,,\\
s_{10}&=\Tr(X_{\uM}^TPX_{\uL})(P^2)_{\uM \uL}\,,&s_{11}&=\Tr(X_{\uM}^TPX_{\uL}P)P_{\uM \uL}\,,
\end{aligned}
\end{equation}
where repeated flat indices are summed. In this basis
\begin{equation}
V_3=\tfrac1{30}(s_1-s_2)-\tfrac1{10}(s_3-s_4+s_6-s_7+s_9+s_{10})-\tfrac1{30}s_5-\tfrac16s_8+\tfrac15s_{11}\,.
\end{equation}
This is the shortest form if $X$ is an arbitrary tensor. Two properties of $X$ shorten it.

\subsection{\texorpdfstring{$X_{\uM}$ lies in $\mathfrak e_{6(6)}$}{X lies in e6(6)}}
The algebra $\mathfrak e_{6(6)}$ has no cubic Casimir. In the $\mbf{27}$ this means $\Tr(a\{b,c\})=0$ for any $a,b,c\in\mathfrak e_{6(6)}$. In our basis the compact generators are antisymmetric and the non-compact ones symmetric, so $\mathfrak e_{6(6)}$ is closed under transposition: $X_{\uM}$, $X_{\uM}^T$ and $P$ all lie in it. This gives three relations,
\begin{equation}\label{eq:R123}
\begin{aligned}
s_1+s_2-s_3-s_4&=\Tr\big([X_{\uM}^T,[X_{\uM},P]]\,P^2\big)=0\,,\\
s_6-s_9&=\Tr\big([X_{\uM}^T,X_{\uL}]\,P^2\big)P_{\uM \uL}=0\,,\\
s_7+s_{10}&=\Tr\big(\{X_{\uM}^T,X_{\uL}\}\,P\big)(P^2)_{\uM \uL}=0\,.
\end{aligned}
\end{equation}
Eliminating $s_4$, $s_9$ and $s_7$ leaves eight terms,
\begin{equation}
V_3=\tfrac2{15}s_1+\tfrac1{15}s_2-\tfrac15(s_3+s_6+s_{10})-\tfrac1{30}s_5-\tfrac16s_8+\tfrac15s_{11}\,.
\end{equation}

\subsection{The linear constraint}
The embedding tensor lies in the $\mbf{351}$ of $\En6$. Then its symmetric part is fixed by an antisymmetric tensor $Z$, $X_{(\uM \uN)}{}^{\uK}=d_{\uM \uN \uQ}Z^{\uQ \uK}$, and all of $X$ is a linear function of $Z$. Every term of $V_3$ is therefore a quadratic form in $Z$ contracted with $d$ tensors, and new linear relations appear. With the structure
\begin{equation}
s_{12}=X_{\uM \uN}{}^{\uK}X_{\uL \uQ}{}^{\uR}\,P_{\uM \uQ}P_{\uN \uL}P_{\uK \uR}\,,
\end{equation}
in which all indices are crossed, we find
\begin{equation}\label{eq:J123}
\begin{aligned}
s_3&=\tfrac23s_1+\tfrac13s_2+\tfrac5{24}s_5+\tfrac7{12}s_{10}-\tfrac14s_{12}\,,\\
s_6&=-\tfrac13s_1-\tfrac13s_2+\tfrac7{18}s_5+\tfrac29s_{10}+\tfrac13s_{12}\,,\\
s_{11}&=-\tfrac13s_1-\tfrac13s_2+\tfrac5{36}s_5-\tfrac5{18}s_{10}-\tfrac76s_{12}\,.
\end{aligned}
\end{equation}
We obtained these three relations numerically, by solving for their coefficients on random embedding tensors in the $\mbf{351}$ at random points of the scalar manifold. The coefficients are rational and the residuals are below $2\times10^{-14}$. They no longer hold if $X_{\uM}$ is only required to lie in $\mathfrak e_{6(6)}$. Substituting them, the terms in $s_1$ and $s_2$ cancel, and
\begin{equation}
V_3=-\tfrac16\,s_8-\tfrac18\,s_5-\tfrac5{12}\,s_{10}-\tfrac14\,s_{12}\,.
\end{equation}
With $G_{XX}=-c^{\Sigma\Delta\Gamma}V_3(P_\Sigma,P_\Delta,P_\Gamma)$ this is Eq.~\eqref{eq:GXX4}.

\subsection{Remarks}
Only the $\mathfrak e_{6}$ algebra and the linear constraint were used. Neither the quadratic constraint nor the condition that the background be a vacuum plays a role, so Eq.~\eqref{eq:GXX4} holds at any point of the scalar manifold and for $P$ along all 42 non-compact directions, Goldstone directions included. This is needed at higher KK levels, where $P(y)$ has components along all 42 directions, including those that are Goldstone modes around vacua with broken gauge symmetry. We enumerated all 124 contractions of $X_{\uM \uN}{}^{\uK}X_{\uL \uQ}{}^{\uR}$ with three matrices $P$: no combination of three or fewer structures reproduces $V_3$, so four is minimal, and 84 four-term combinations reproduce it exactly. These combinations differ by structures that are proportional to each other, and we chose for Eq.~\eqref{eq:GXX4} the best conditioned of them.

\section{Direct evaluation and determination of the cubic formula}\label{app:fit}
We give here the details of Sections~\ref{sec:oracle} and~\ref{sec:bootstrap}: the steps of the direct evaluation, the fit of Eq.~\eqref{eq:Gfull}, its tests, and the test of the mixing with the trace of the metric. 

\subsection{The direct evaluation}
The direct evaluation proceeds in four steps. First, we build the twist matrix of $S^5$ explicitly~\cite{Hohm:2014qga} and check that it reproduces the embedding tensor~\eqref{eq:XS5} and the matrices $\cT_{\uM}$ through Eqs.~\eqref{eq:frame} and~\eqref{eq:Tdef}. Second, given fluctuations $\phi^{\alpha\Sigma}$, we form $\cM_{MN}(y)$ by Eq.~\eqref{eq:ansatz} and evaluate the potential density $\sqrt{|g|}\,V$ at any point $y$ of the sphere, with all its internal derivatives. For a vacuum other than the round sphere, we insert the coset representative of the vacuum between $U$ and the exponential. Third, the density contains a total derivative, which is singular at the equator of the coordinates we use. Instead of the lagrangian density itself, we therefore work with the field equation. Write $\ell(\cM,\partial\cM;y)$ for the density, and let $\delta_1\cM=\frac{d}{d\epsilon}\cM[\phi+\epsilon\phi_1]\big|_{\epsilon=0}$ be the variation of $\cM$ in the direction of a fluctuation $\phi_1$. The Euler--Lagrange expression contracted with $\delta_1\cM$ is
\begin{equation}\label{eq:localEOM}
E_1(y;\phi)=\frac{d}{d\epsilon}\,\ell\big(\cM[\phi+\epsilon\phi_1]\big)\Big|_{\epsilon=0}-\partial_i\Big(\frac{\partial\ell}{\partial(\partial_i\cM_{MN})}\,\delta_1\cM_{MN}\Big)\,,
\end{equation}
where $\partial_i$ are the derivatives along the five coordinates $y^i$ of the sphere, and the second term is the divergence of the current $\frac{\partial\ell}{\partial(\partial_i\cM_{MN})}\delta_1\cM_{MN}$. Subtracting it turns the variation of $\ell$ into the Euler--Lagrange expression contracted with $\delta_1\cM$. This expression contains no derivative of $\delta_1\cM$, and a total derivative in $\ell$ does not contribute to it; in particular $E_1$ does not see the singular total derivative. Since the subtracted term is a divergence, the integral of $E_1$ over the sphere is still the variation of the action. We then set $\phi=a_2\phi_2+a_3\phi_3$ and take
\begin{equation}\label{eq:q3}
\partial_{a_2}\partial_{a_3}\,E_1(y;a_2\phi_2+a_3\phi_3)\big|_{a_2=a_3=0}\,,
\end{equation}
which is exactly the part of $E_1$ bilinear in $\phi_2$ and $\phi_3$, with no truncation of the exponential in Eq.~\eqref{eq:ansatz}. After integration over the sphere it gives $\lambda(\phi_1,\phi_2,\phi_3)$: since $\cV_3$ is cubic, this part is $6\lambda(\phi_1,\phi_2,\phi_3)$, once the factor $\tfrac1{12}$ of Eq.~\eqref{eq:L5} is included.

Finally, all the derivatives above are computed by automatic differentiation~\cite{jax}, in forward mode: the internal derivatives $\partial_i\cM$ entering $\ell$, the variation in $\epsilon$ (a Jacobian--vector product), the derivative of $\ell$ with respect to $\partial_i\cM$, the divergence in Eq.~\eqref{eq:localEOM}, and the two derivatives in $a_2$ and $a_3$ of Eq.~\eqref{eq:q3}. Automatic differentiation gives the derivatives of the numerical function exactly, up to rounding, without finite differences and without any symbolic expansion of $\cM$ or of $V$. After multiplication by $\rho^3$, the integrand~\eqref{eq:q3} is a polynomial on the sphere, of degree $\sigma=n_1+n_2+n_3$ in the coordinates $Y^a$. We sample it at random points, fit it on a basis of monomials, and integrate the monomials exactly. The quality of the polynomial fit is a check of the evaluation. Its relative residual is $10^{-13}$ for $\sigma\le4$, $10^{-10}$ for $\sigma=6$ and $10^{-7}$ for $\sigma=8$. One coupling takes between one and ten minutes.

\subsection{Fit and tests of the formula}
The four-term form~\eqref{eq:GXX4} of $G_{XX}$ was found in two ways: directly from the supergravity potential, as explained in Appendix~\ref{app:GXX}, and by fitting the 124 possible contractions of $XXPPP$ to the exact $V_3$ at random points of the scalar manifold, and checked to $10^{-13}$ on fresh points (Table~\ref{tab:dataG}).

For $G_{X\cT}$ and $G_{\cT\cT}$ we enumerate all ways of contracting the indices in the ansatz of Section~\ref{sec:bootstrap}, discarding only the traces of a single generator, which vanish. This gives 672 structures for $G_{X\cT}$ and 136 for $G_{\cT\cT}$, 808 in total. Each one is evaluated as a symmetric trilinear form of three physical fields.

On 75 random triples of physical fields at levels $(0,1,1)$ around the $\SO5$, $\SU2\times\U1$ and $\SU2\times\U1\times\U1$ vacua, the matrix of the values of the structures has numerical rank 9: the singular values drop from $0.03$ to $3\times10^{-15}$. We keep 9 of the 808 structures whose values on these triples are linearly independent: the first 9 pivots of a QR decomposition with column pivoting of this matrix, with normalised columns. This choice uses only the data at levels $(0,1,1)$, and it was not changed after the comparisons at higher levels. We then fit $-12\lambda-G_{XX}$, with $\lambda$ from the direct evaluation, on 36 triples, twelve around each vacuum.

The fit is exact up to numerical accuracy: the residual is $3\times10^{-12}$, and the coefficients are simple rational numbers. Three of them vanish, which leaves the six terms of Eq.~\eqref{eq:Gfull}. Another choice of the 9 structures gives a formula that differs from Eq.~\eqref{eq:Gfull} by structures that vanish on physical fields at levels $(0,1,1)$. On 108 further triples at levels $(0,1,1)$, not used in the fit, 88 around these three vacua and 20 around the round sphere, the largest relative deviation is $1.4\times10^{-12}$. We also computed the rank at levels $(0,2,2)$, $(0,3,3)$, $(1,1,2)$, $(2,2,2)$ and $(1,2,3)$, on 60 draws per level and vacuum, 25 for $(1,2,3)$, around the four vacua. It is 9 around the three vacua of the fit and 2 or 3 around the round sphere, and the matrix of all 1299 draws together, $(0,1,1)$ included, still has rank 9: its singular values drop from 2 to $6	imes10^{-14}$. The linear relations between the structures found at levels $(0,1,1)$ thus hold at all these levels, and any choice of the 9 structures gives the same formula there. At higher levels, Eq.~\eqref{eq:Gfull} is tested against the direct evaluation, with the results of Table~\ref{tab:valid}. The deviations at higher levels are compatible with the accuracy of the direct evaluation itself: for $(1,3,4)$, doubling the number of sample points reduces the deviation from $4\times10^{-6}$ to $5\times10^{-7}$.
\begin{table}[t]
\centering
\begin{tabular}{@{}l|c|c|c@{}}
\toprule
 & & \multicolumn{2}{c}{largest relative deviation}\\
levels & triples per vacuum & $\SO6$, $\SU2\times\U1$ & $\SO5$, $\SU2\times\U1\times\U1$\\
\midrule
$(0,1,1)$ & 20, 52, 18, 18 & $1.4\times10^{-12}$ & $8\times10^{-13}$\\
$(1,1,2)$ & 12 & $2\times10^{-10}$ & $8\times10^{-8}$\\
$(0,2,2)$ & 12 & $1\times10^{-10}$ & $2\times10^{-8}$\\
$(2,2,2)$ & 3 & $4\times10^{-8}$ & $6\times10^{-8}$\\
$(1,2,3)$ & 3 & $3\times10^{-7}$ & $9\times10^{-8}$\\
$(0,3,3)$ & 3 & $9\times10^{-8}$ & $9\times10^{-8}$\\
$(1,3,4)$ & 2 & $4\times10^{-6}$ & $6\times10^{-5}$\\
\bottomrule
\end{tabular}
\caption{The formula~\eqref{eq:Gfull} compared with the direct evaluation of the potential, with no further fit. At levels $(0,1,1)$ the triples are those not used in the fit, around the $\SO6$, $\SU2\times\U1$, $\SO5$ and $\SU2\times\U1\times\U1$ vacua in this order. The deviations are relative to each coupling; the values $8\times10^{-8}$ at $(1,1,2)$ and $6\times10^{-5}$ at $(1,3,4)$ come from couplings $10^3$ and $20$ times smaller than the others at the same levels, and relative to the largest coupling at these levels they are $5\times10^{-11}$ and $3\times10^{-6}$. The potentials of the four vacua are $V/V_{\SO6}=1$, $1.0400$, $1.1199$ and $1.125$ for the $\SO6$, $\SO5$, $\SU2\times\U1$ and $\SU2\times\U1\times\U1$ vacua.}\label{tab:valid}
\end{table}

Table~\ref{tab:dataG} summarises the data behind $G_{XX}$ and Eq.~\eqref{eq:Gfull}, and the check of the evaluation on the sphere used in Section~\ref{sec:s5}.
\begin{table}[ht]
\centering\small
\begin{tabular}{@{}>{\raggedright\arraybackslash}p{24mm}|>{\raggedright\arraybackslash}p{50mm}|>{\raggedright\arraybackslash}p{52mm}|l@{}}
\toprule
formula & how it was obtained & tests without refit & deviation\\
\midrule
$G_{XX}$, \eqref{eq:GXX4} & Fit of the 124 contractions of $XXPPP$ to the exact $V_3$. Data: the four vacua and 30 random points of $\En6/\USp8$ far from any vacuum, with 8 random $P$ along all 42 directions at each point. Reduction explained in Appendix~\ref{app:GXX}. & 70 new points and matrices $P$ & $1\times10^{-13}$\\
 & & level 0 at the four vacua, physical and Goldstone directions separately & $4\times10^{-14}$\\
 & & levels $(1,1,2)$, $(0,2,2)$, $(2,2,2)$, $(1,2,3)$, $(0,3,3)$, $(2,3,3)$, $(1,3,4)$ at the four vacua and at two random points & $6\times10^{-12}$\\
\midrule
$G_{X\cT}+G_{\cT\cT}$, \eqref{eq:Gfull} & Ansatz of 808 structures; rank 9 at $(0,1,1)$ and at all levels computed, up to $(1,2,3)$; fit on 36 draws, residual $3\times10^{-12}$; rational coefficients. & 108 further draws at $(0,1,1)$, four vacua & $1.4\times10^{-12}$\\
 & & levels up to $(1,3,4)$ around the four vacua, Table~\ref{tab:valid} & $6\times10^{-5}$\\
\midrule
cubature evaluation on $S^5$ & Section~\ref{sec:extraction}; no fit & against an implementation of Eq.~\eqref{eq:Gfull} that stores $c_{\Sigma\Delta\Gamma}$ & $10^{-14}$\\
\bottomrule
\end{tabular}
\caption{Data behind the general formula. A \emph{draw} is a random choice of the three states at fixed levels; see Appendix~\ref{app:data} for the terminology.}\label{tab:dataG}
\end{table}

\subsection{Mixing with the trace of the metric}
To test the mixing of the scalars with the trace $h^\mu{}_\mu$ of the metric fluctuation, we extended the direct evaluation to a Weyl rescaling of the external metric, $g_{\mu\nu}\to e^{2w(y)}g_{\mu\nu}$, with $w$ expanded on the harmonics. Around all four vacua, the quadratic mixing between $w$ and the physical scalars vanishes, to $3\times10^{-8}$, for the levels (scalars, Weyl mode) $(1,1)$, $(1,2)$, $(2,2)$, $(1,3)$, $(0,2)$ and $(3,1)$. For $(2,4)$ and $(4,2)$ it is below $10^{-6}$, that is $2\times10^{-5}$ relative to the mass terms, within the accuracy of the evaluation at these levels. It is non-zero only for Goldstone modes at the level of the Weyl mode, as expected since the mode $[k,0,0]$ at level $k$ is absorbed by the massive graviton~\cite{Malek:2020yue}. On the round sphere, these pairs include all those that $\SO6$ allows with $s$ at level $k-2\le2$ and with $t$ at level $k+2\le4$, except $(2,0)$: a constant $w$ and the singlet $t$ at level 2. This pair needs no computation: for constant $w$ the potential depends on $w$ only through the factor $\sqrt{|g|}$, so that its mixing with the scalars is proportional to the first derivative of the potential, which vanishes at a vacuum.

\section[Comparison with the formula of the previous paper]{Comparison with the formula of~\cite{Duboeuf:2023cth}}\label{app:oldformula}
The cubic formula of~\cite{Duboeuf:2023cth}, Eqs.~(4.3)--(4.5) there, has the structure of Eq.~\eqref{eq:Gstructure}, with other terms $G_{X\cT}$ and $G_{\cT\cT}$. We used it to compute the couplings of 40 triples of physical fields at levels $(0,1,1)$, ten around each vacuum, and compared them with the direct evaluation. The largest relative deviation is $30\%$ around the round sphere, $39\%$ around the $\SO5$ vacuum, $47\%$ around the $\SU2\times\U1$ vacuum and $34\%$ around the $\SU2\times\U1\times\U1$ vacuum.

The formula of~\cite{Duboeuf:2023cth} differs from Eq.~\eqref{eq:Gfull} in three ways. First, the prefactor $\tfrac16$ of Eq.~(4.4) there should be $\tfrac13$. Second, its $XX$ term, Eq.~(4.5) there, equals $G_{XX}$ of Eq.~\eqref{eq:GXX4} on the physical fields of level 0, but not along the Goldstone directions of level 0, which enter $P(y)$ at higher levels (Section~\ref{sec:bootstrap}). Third, around a general vacuum its terms $G_{X\cT}$ and $G_{\cT\cT}$ do not contain enough structures: even if the coefficients of all the terms of Eqs.~(4.3)--(4.5) there are fitted to the direct evaluation, a deviation of about $28\%$ remains at levels $(0,1,1)$.

On the round sphere only the first difference remains. The gauge group $\SO6$ is unbroken, so there are no Goldstone directions at level 0, and Eq.~(4.5) of~\cite{Duboeuf:2023cth} coincides with $G_{XX}$ on all 42 directions. The term of Eq.~(4.4) there that contains the Killing form, with coefficient $\tfrac18$, is proportional to $\Tr(X_{\uM}P)$, where $(X_{\uM})_{\uN}{}^{\uK}=X_{\uM\uN}{}^{\uK}$. It vanishes, since on the round sphere every $X_{\uM}$ is a compact generator, hence antisymmetric, while $P$ is symmetric; around the other vacua the dressed embedding tensor no longer has this property. If the prefactor $\tfrac16$ of Eq.~(4.4) is replaced by $\tfrac13$, Eqs.~(4.3)--(4.5) coincide with Eq.~\eqref{eq:Gfull} to $10^{-14}$ on seven random triples at levels $(1,1,2)$ and $(2,2,2)$ around the round sphere, and at levels $(0,1,1)$ the repaired formula agrees with the direct evaluation to $10^{-12}$ on 20 triples. For three fields of the tower $s$ it also coincides with Eq.~\eqref{eq:Gfull} at levels $(0,2,2)$ and $(1,2,3)$. We have not checked it at higher levels.

The error was not seen in~\cite{Duboeuf:2023cth} for the following reasons. The vanishing of couplings derived there follows from the structure of the couplings, built from $X$, $\cT$ and $c$, and does not depend on the coefficients. Eq.~\eqref{eq:Gfull} has the same structure, so these selection rules are not affected. The only explicit coupling on AdS$_5\times S^5$ is $sss$, Eq.~(5.24) there, $\cG=\tfrac14(\sigma+2)(\sigma+4)\,J$, which agrees with Table~\ref{tab:summary} and was compared with~\cite{Lee:1998bxa} for its dependence on the levels, but does not follow from the formulas as printed. On the round sphere, Eq.~(4.6) there, a form of the formula for embedding tensors in the $\mbf{36}$ of $\USp8$, coincides numerically with Eqs.~(4.3)--(4.5). For three fields of the tower $s$, both give
\begin{equation}
\cG_{\rm printed}(s,s,s)=\tfrac14\big(\sigma^2+2\sigma+8\big)\,J=\cG(s,s,s)-\sigma J\,,
\end{equation}
which we checked at levels $(0,1,1)$, $(1,1,2)$, $(0,2,2)$, $(2,2,2)$ and $(1,2,3)$. The term $X\cT$ of Eq.~(4.4) contributes exactly $\sigma J$ to this channel. Eq.~(5.24) of~\cite{Duboeuf:2023cth} is therefore obtained with this term at twice its printed weight, that is with the prefactor $\tfrac13$. The error lies in the printed Eqs.~(4.4) and~(4.6), not in the coupling $sss$. Since this coupling is the only one that was computed explicitly, nothing in~\cite{Duboeuf:2023cth} revealed it.

Among the scalar results of~\cite{Duboeuf:2023cth}, the error therefore affects Eqs.~(4.3)--(4.5) there and any coupling computed from them. The identification of the tower $u$, corrected in Section~\ref{sec:s5review}, is a separate point.

\section{Derivation of the master formula}\label{app:universal}
We derive here Eq.~\eqref{eq:universal} from Eq.~\eqref{eq:Gfull}, and then the formulas~\eqref{eq:gtwo} and~\eqref{eq:xuu}. Throughout, $\phi_1,\phi_2,\phi_3$ are fields of the neutral towers $s$, $t$, $u$, extended off the sphere as in Section~\ref{sec:master}, and $\avg{\cdot}$ is the average over $S^5$. Every step below was also checked numerically on random states (Table~\ref{tab:dataN}).

\subsection{Properties of the fields and integrals on the sphere}
With the extensions~\eqref{eq:ntilde}, the fields of the three towers are divergence-free and harmonic, and the eigenvalue equation~\eqref{eq:Keigen} can be written with a single derivative,
\begin{equation}\label{eq:extprops}
\partial_a\phi_{ab}=0\,,\qquad\partial_c\partial_c\phi_{ab}=0\,,\qquad Y_a\,\partial_b\phi_{ac}=-e\,\phi_{bc}\,.
\end{equation}
The fields of $s$ and $t$ are moreover \emph{closed}: $\phi_{ab}=\partial_a\partial_b\mathcal P$, with $\mathcal P$ harmonic of degree $\nt+2$, so that
\begin{equation}\label{eq:closed}
\partial_c\phi_{ab}=\partial_a\phi_{cb}\,,\qquad Y_a\phi_{ab}=(\nt+1)\,\partial_b\mathcal P\,,\qquad Y\!\cdot\phi\cdot Y=(\nt+1)(\nt+2)\,\mathcal P\,.
\end{equation}
The invariants $J$ and $S$ only involve the values of the fields on the sphere and the tangent operators $K_{ab}$, so they do not depend on the extension; $D_3$ does.

We use three identities for integrals on the sphere, which hold for any homogeneous degrees, including the negative degrees of the Kelvin extensions. For a vector field $V_a$ homogeneous of degree $p$, the divergence theorem on a shell gives
\begin{equation}\label{eq:spherediv}
\avg{\partial_aV_a}=(p+5)\,\avg{Y_aV_a}\,.
\end{equation}
For any function $f$, $\avg{K_{ab}f}=0$. For $F$ homogeneous of degree $d_F$ and $H$ harmonic of degree $d_H$, self-adjointness of the Laplacian on $S^5$ gives
\begin{equation}\label{eq:spherelap}
\avg{H\,\partial_c\partial_cF}=\big[d_F(d_F+4)-d_H(d_H+4)\big]\avg{HF}\,.
\end{equation}
Finally we split $D_3$ and $S$ of Eq.~\eqref{eq:DS} according to the underived field,
\begin{equation}
D^{(k)}=\avg{(\partial_c\phi_{i\,ab})(\partial_a\phi_{j\,cd})\,\phi_{k\,bd}}\,,\qquad S_k=\avg{\phi_{k\,ce}\,(K_{cd}\,\phi_{i\,ab})(K_{ed}\,\phi_{j\,ab})}\,,
\end{equation}
with $\{i,j,k\}=\{1,2,3\}$, so that $D_3=2\sum_kD^{(k)}$ and $S=\sum_kS_k$. Both are symmetric in $i\leftrightarrow j$.

\subsection{Term-by-term evaluation}
Fix an ordering $(i,j,k)$ of the three fields, assigned to $(P_\Sigma,P_\Delta,P_\Gamma)$ in Eq.~\eqref{eq:Gfull}. We call $\tau_1,\tau_2,\tau_3$ the three terms of $G_{X\cT}$, in the order in which they are written, $\tau_4$ the first term of $G_{\cT\cT}$, in which both $\cT$'s act on $\phi_i$, and $\tau_5$, $\tau_6$ the two terms in the bracket of the second line, in which they act on $\phi_i$ and $\phi_j$. With $G_{XX}=4J$ (Section~\ref{sec:master}), Eq.~\eqref{eq:lamG} reads
\begin{equation}\label{eq:lamterms}
\lambda=-\frac1{12}\Big(4J+\frac16\sum_{(i,j,k)}\sum_{m=1}^6\tau_m\Big)\,,
\end{equation}
where the first sum runs over the six orderings. We now evaluate each $\tau_m$ with the dictionary~\eqref{eq:SO6dict}. Two facts are used throughout. First, the $E_A$ are complete, $\sum_A(E_A)_{ab}(E_A)_{cd}=\delta_{ac}\delta_{bd}-\delta_{ad}\delta_{bc}$, so that a sum over $A$ of $\cT_A$ acting on one field and $E_A$ acting on another becomes a contraction of $K_{ab}$ with matrix indices. Second, by Eq.~\eqref{eq:Keigen}, a Killing operator whose two indices are both contracted with the same field acts as the number $e$.

We start with the terms $\tau_1$, $\tau_2$, $\tau_3$. In $\tau_1$ and $\tau_2$ the structure constants $X$ and the Killing vector of $\cT$ are contracted with each other. By completeness the result is $K_{ab}$ contracted with the matrix indices of $\phi_i$, and Eq.~\eqref{eq:Keigen} gives
\begin{equation}
X_{AB}{}^C\,(\cT_B\phi_i\;\phi_j\phi_k)_{AC}=2e_i\,J\,,\qquad X_{AB}{}^C\,(\phi_j\phi_k\;\cT_B\phi_i)_{AC}=-2e_i\,J\,,
\end{equation}
so that $\tau_1=-3e_iJ$ and $\tau_2=-9e_iJ$. In $\tau_3$ the indices of the Killing vector are both carried by $\phi_i$; by Eq.~\eqref{eq:Keigen} they give a symmetric matrix, which is contracted with an antisymmetric one, and $\tau_3=0$.

For $\tau_5$, the argument used for $\tau_3$ gives $\tau_5=0$. The term $\tau_6$ is directly a contraction of the type of $S$: the trace $\Tr(P_\Sigma P_\Delta)$ over the $\mbf{27}$ is $6$ times the trace of the $6\times6$ matrices, and
\begin{equation}
\tau_6=3\,S_k\,.
\end{equation}

The term $\tau_4$ is the longest. Here both $\cT$'s act on $\phi_i$, which sits between $\phi_j$ and $\phi_k$. Expanding the products of the matrices $(P)_{AB}$ of Eq.~\eqref{eq:SO6dict} gives eight orderings of the $6\times6$ matrices. In each of them we move the Killing vectors with Eq.~\eqref{eq:Keigen} and $\avg{Kf}=0$, and find
\begin{equation}\label{eq:t4}
\tau_4=6\big[-\Xi_{ij;k}+(e_k-1)\,\Psi_{i;jk}+e_i(e_i-1)\,J\big]\,,
\end{equation}
with the two contractions
\begin{equation}
\Xi_{ij;k}=\avg{(K_{ab}\phi_{i\,pq})(K_{rb}\phi_{j\,ap})\,\phi_{k\,qr}}\,,\qquad\Psi_{i;jk}=\avg{(K_{ab}\phi_{i\,pr})\,\phi_{j\,ap}\,\phi_{k\,rb}}\,.
\end{equation}
For $\Psi$ we integrate $K_{ab}$ by parts onto $\phi_j$ and $\phi_k$, where it acts with Eq.~\eqref{eq:Keigen}:
\begin{equation}
\Psi_{i;jk}=(e_j-e_k)\,J\,.
\end{equation}
For $\Xi$ we move $K_{ab}$ off $\phi_i$ in the same way. The term in which both Killing vectors act on $\phi_j$ is fixed by the commutator $[K_{ab},K_{rb}]=-4K_{ar}$ and Eq.~\eqref{eq:Keigen}: $K_{ab}K_{rb}\phi_{j\,ap}=(4e_j-e_j^2)\,\phi_{j\,rp}$. In the remaining term we expand both Killing vectors in $Y$ and $\partial$, and use Eq.~\eqref{eq:extprops} and $Y\!\cdot\partial=\nt$ on each field. The only contraction that does not reduce to $J$ is $D^{(i)}$, and
\begin{equation}
\Xi_{ij;k}=(e_j^2-4e_j)\,J-\big(e_je_k+\nt_je_k+\nt_ke_j\big)J-D^{(i)}\,.
\end{equation}

Finally, we insert these values in Eq.~\eqref{eq:lamterms}. Over the six orderings, each $D^{(k)}$ and each $S_k$ occurs twice. The derivative terms give $-\tfrac1{12}(D_3+S)$, and the coefficient of $J$ is $-\gamma/6$, with $\gamma$ the polynomial of Eq.~\eqref{eq:universal}. This proves Eq.~\eqref{eq:universal}, since $\cG=-6\lambda$. The decomposition of $\lambda=-\cG/6$ for $uuu$ by terms, for instance, is $-\tfrac13J$ from $G_{XX}$, $\tfrac14J$ and $\tfrac34J$ from $\tau_1$ and $\tau_2$, $-\tfrac{\sigma+6}3J-\tfrac1{12}D_3$ from $\tau_4$ and $-\tfrac1{12}S$ from $\tau_6$.

\subsection{Channels with closed fields}
When some fields are closed, $D^{(k)}$ and $S_k$ reduce further. Let
\begin{equation}\label{eq:Ek}
\mathcal I_k=\avg{\Tr(\partial_c\phi_i\,\partial_c\phi_j\,\phi_k)}=\tfrac12\big[(\nt_i+\nt_j)(\nt_i+\nt_j+4)-\nt_k(\nt_k+4)\big]J\,,
\end{equation}
where the value follows from Eq.~\eqref{eq:spherelap} with $F=\phi_i\phi_j$ and $H=\phi_k$. If $\phi_i$ or $\phi_j$ is closed, Eq.~\eqref{eq:closed} exchanges the derivative index of $D^{(k)}$ with a matrix index, and $D^{(k)}=\mathcal I_k$. For $S_k$, we integrate one Killing vector by parts; the term in which it acts on $\phi_k$ vanishes by Eq.~\eqref{eq:Keigen}. Expanding the two Killing vectors and using Eq.~\eqref{eq:spherediv},
\begin{equation}\label{eq:Sgeneral}
S_k=\avg{\phi_{k\,ce}\,\partial_c\phi_{i\,ab}\,\partial_e\phi_{j\,ab}}+(2\nt_j-\tilde\sigma-2)\,\avg{Y_c\phi_{k\,ce}\,\phi_{i\,ab}\,\partial_e\phi_{j\,ab}}\,,
\end{equation}
with $\tilde\sigma=\nt_1+\nt_2+\nt_3$. If $\phi_i$ is closed, the first term follows from Eq.~\eqref{eq:spherediv} applied to $V_a=\phi_{k\,ce}\,\phi_{i\,cb}\,\partial_e\phi_{j\,ab}$:
\begin{equation}\label{eq:Hterm}
\avg{\phi_{k\,ce}\,\partial_c\phi_{i\,ab}\,\partial_e\phi_{j\,ab}}=-(\tilde\sigma+4)\,e_j\,J-D^{(i)}\,.
\end{equation}

Consider first one closed field and two fields $u$. Let $\phi_1$ be of type $s$ or $t$, and $\phi_2,\phi_3$ of type $u$. Since $Y_a\phi_{ab}=0$ for $u$, the second term of Eq.~\eqref{eq:Sgeneral} vanishes for $k=2,3$, and Eq.~\eqref{eq:Hterm} gives $S_2=S_3=-(\tilde\sigma+4)J-D^{(1)}$. With $D^{(2)}=\mathcal I_2$ and $D^{(3)}=\mathcal I_3$,
\begin{equation}
D_3+S_2+S_3=2(\mathcal I_2+\mathcal I_3)-2(\tilde\sigma+4)J=2(\nt_1-1)(\tilde\sigma+4)\,J\,,
\end{equation}
and $D^{(1)}$ drops out. With $e=(-\nt_1,1,1)$, the polynomial of Eq.~\eqref{eq:universal} is $\gamma=-(\nt_1-1)(\tilde\sigma+4)$. The terms $-\tfrac16\gamma J$ and $-\tfrac1{12}(D_3+S_2+S_3)$ cancel, and
\begin{equation}
\lambda(N,u,u)=-\tfrac1{12}\,S_1\,,\qquad N=s,t\,.
\end{equation}
In $S_1$ the matrix indices of $\phi_2$ and $\phi_3$ are contracted with each other, so $\phi_{2\,ab}$ and $\phi_{3\,ab}$ behave as scalar harmonics of degrees $n_2$ and $n_3$. Writing $\phi_1=\partial\partial\mathcal P$ with $\mathcal P$ of degree $k=\nt_1+2$, and splitting the derivatives into radial and tangent parts, two integrations by parts of three scalar harmonics give
\begin{equation}
S_1=2\,(\beta_1+1)(\beta_2+1)(\beta_3+1)(\sigma+6)\,\avg{\mathcal P\,\Tr(\phi_2\phi_3)}\,.
\end{equation}
The computation only uses the degree $k$ of $\mathcal P$, and gives the same result for $s$, with $k=n_1+2$, and for $t$, with $k=-n_1-2$. With $Y\!\cdot\phi_1\cdot Y=(\nt_1+1)(\nt_1+2)\,\mathcal P$, this is Eq.~\eqref{eq:xuu}.

Consider next two closed fields and a field $u$. Let $\phi_1,\phi_2$ be closed and $\phi_3$ of type $u$. Every $D^{(k)}$ equals $\mathcal I_k$, so that
\begin{equation}\label{eq:Dreduced}
D_3=2(\mathcal I_1+\mathcal I_2+\mathcal I_3)=\tilde\sigma(\tilde\sigma+4)\,J\,.
\end{equation}
For $S_3$ the second term of Eq.~\eqref{eq:Sgeneral} vanishes and Eq.~\eqref{eq:Hterm} gives $S_3=\mathcal I_3$. For $S_1$ and $S_2$ the second term no longer vanishes; Eq.~\eqref{eq:spherediv} applied to $V_a=Y_c\phi_{1\,ce}\,\phi_{3\,ab}\,\phi_{2\,eb}$ and the transversality of $\phi_3$ give it, and
\begin{equation}
S_1=S_2=\mathcal I_3-2(\nt_1+1)(\nt_2+1)\,J\,.
\end{equation}
Inserting these values in Eq.~\eqref{eq:universal} with $e=(-\nt_1,-\nt_2,1)$ gives $\cG=gJ$ with the second function of Eq.~\eqref{eq:gtwo}.

For three closed fields, Eq.~\eqref{eq:Dreduced} still holds, and the second term of Eq.~\eqref{eq:Sgeneral} is now a product of three scalar harmonics. Writing $\phi_k=\partial\partial\mathcal P_k$ and using Eq.~\eqref{eq:spherelap} twice, both $J$ and this term are multiples of $\avg{\mathcal P_1\mathcal P_2\mathcal P_3}$. Comparing them gives
\begin{equation}\label{eq:JT}
J=\tfrac18\,\varpi(\varpi+2)(\varpi+4)\,(p_1+p_2-p_3)(p_1-p_2+p_3)(-p_1+p_2+p_3)\,\avg{\mathcal P_1\mathcal P_2\mathcal P_3}\,,
\end{equation}
with $p_i=\nt_i+2$ and $\varpi=p_1+p_2+p_3$, and finally, without denominator,
\begin{equation}
S_k=\mathcal I_k-(\nt_k+1)(\nt_i+\nt_j-\nt_k)\,J\,.
\end{equation}
With $e_i=-\nt_i$, Eq.~\eqref{eq:universal} gives $\cG=gJ$ with the first function of Eq.~\eqref{eq:gtwo}. This completes the derivation of the formulas of Section~\ref{sec:explicit} for the neutral towers.

\section{Details of the superconformal reconstruction}\label{app:scft}
We give here the ingredients of Section~\ref{sec:scft} needed to reproduce it.

\subsection{Ward identities}
We use the superconformal transformations of~\cite{Howe:1998zi},
\begin{equation}
\delta X=\mathsf b+\mathsf aX+X\mathsf d+X\mathsf cX\,,\qquad\delta\mathbb O_p=\mathcal V\,\mathbb O_p+p\,\operatorname{str}(\mathsf a+X\mathsf c)\,\mathbb O_p\,,
\end{equation}
where $\mathcal V$ is the vector field of $\delta X$. Products of matrices keep their Grassmann order. For the block of $\mathsf c$ along $x$, a matrix $C_{\dot\alpha\alpha}$, and the block of $\mathsf d$ along $y$, a matrix $D_{a'a}$, the relevant generators are
\begin{equation}
\begin{aligned}
\mathcal K_C&=(xCx)\cdot\partial_x+(xC\Theta)\cdot\partial_\Theta+(\Pi Cx)\cdot\partial_\Pi+(\Pi C\Theta)\cdot\partial_y+p\operatorname{tr}(xC)\,,\\
\mathcal R_D&=(\Theta D\Pi)\cdot\partial_x+(\Theta Dy)\cdot\partial_\Theta+(yD\Pi)\cdot\partial_\Pi+(yDy)\cdot\partial_y-p\operatorname{tr}(yD)\,.
\end{aligned}
\end{equation}
A projector is a linear functional $L$ on superfields, evaluated at $x=y=0$, such that $L\circ\mathcal K_C=0$ and $L\circ\mathcal R_D=0$ for all $C$ and $D$, on an arbitrary test function. We order the Grassmann coordinates as $\Theta^{11'},\Theta^{12'},\Theta^{21'},\Theta^{22'},\Pi^{1\dot1},\Pi^{1\dot2},\Pi^{2\dot1},\Pi^{2\dot2}$, use left derivatives, and write $[M]$ for the coefficient of the ordered monomial $M$. The most general functional with leading monomial of order $(r,s)$, the internal weights of the tower and Lorentz spin zero is a combination of $\partial_x^k\partial_y^k[\cdots]$ with $k\le\min(r,s)$. These spaces have dimension 3 for $u$ and $w_\pm$ and 6 for $t$. The Ward identities, solved over the rational functions of $p$, leave a one-dimensional kernel in each case, which gives Eq.~\eqref{eq:projectors}.

The extraction maps $\mathscr E_I$ of Eq.~\eqref{eq:projectors} are defined with commuting polarisations $z^{a'}$ and $w^a$, after the action of the polynomials in $\mathsf A$, $\mathsf B_x$, $\mathsf B_y$. For $u$, substitute $\Theta^{\alpha a'}=\vartheta^\alpha z^{a'}$ and $\Pi^{a\dot\alpha}=w^a\bar\vartheta^{\dot\alpha}$, and take the coefficient of $\vartheta^1\vartheta^2\bar\vartheta^{\dot1}\bar\vartheta^{\dot2}$. For $w_+$, keep the four $\Theta$, substitute $\Pi^{a\dot\alpha}=w^a\bar\vartheta^{\dot\alpha}$, and take the coefficient of $\Theta^4\bar\vartheta^{\dot1}\bar\vartheta^{\dot2}$; for $w_-$, exchange the roles of $\Theta$ and $\Pi$. For $t$, take the coefficient of $\Theta^4\Pi^4$. For $v_+$ and $f_-$ the coefficient of the leading monomial is taken with its sign, and for $v_-$ and $f_+$ with the opposite sign; this fixes the phases of the charged pairs.

The norms $N_I(p)$ were computed by applying the projectors at both points of the two-point function, at $x_{12}=y_{12}=\mathbf1$ and with $p$ symbolic, with the identity
\begin{equation}
\partial_{00}^{a}\partial_{01}^{b}\partial_{10}^{c}\partial_{11}^{d}\big[(\det M)^q M_{00}^{A}M_{01}^{B}M_{10}^{C}M_{11}^{D}\big]_{M=\mathbf1}=\frac{(-1)^k\,b!\,c!}{k!}\,(q)_{\underline k}\,(q-k+A)_{\underline a}\,(q-k+D)_{\underline d}\,,
\end{equation}
valid when $k=b-B=c-C\ge0$, the left-hand side vanishing otherwise; here $(q)_{\underline k}=q(q-1)\cdots(q-k+1)$. The same identity is used for the three-point functions in the frame of Section~\ref{sec:scft}. As a check, the term of $\mathscr D_t$ without Grassmann coordinates is $-(\det\partial_x)^2(\det\partial_y)^2/(p^2(p^2-1))$, and the Cayley identity $(\det\partial_M)^2(\det M)^q=q^2(q^2-1)(\det M)^{q-2}$ gives $N_t$ directly.

\subsection{Representatives and their norms}
With $Z=Z(y)$ of Eq.~\eqref{eq:Zy}, let $U(y;w,z)=w^az^{a'}\partial_{y^{aa'}}Z(y)$, so that $Z\cdot U=U\cdot U=0$, and
\begin{equation}
\zeta=Z\cdot Y\,,\qquad A_a=\zeta\,U_a-(U\cdot Y)\,Z_a\,,\qquad r^2=Y^aY^a\,.
\end{equation}
The self-dual and anti-self-dual three-forms
\begin{equation}
\Omega_+(y,z)=Z\wedge U(y;e_1,z)\wedge U(y;e_2,z)\,,\qquad\Omega_-(y,w)=Z\wedge U(y;w,e_1)\wedge U(y;w,e_2)\,,
\end{equation}
with components given by determinants, satisfy $*\Omega_\pm=\mp i\,\Omega_\pm$ for $\epsilon_{123456}=1$; the charge $+1$ is that of $\Omega_+$. The representatives of the towers at level $n$ are
\begin{equation}
\begin{gathered}
\Phi_s=Z_aZ_b\,\zeta^n\,,\qquad\Phi_u=A_aA_b\,\zeta^{n-2}\,,\qquad\omega^{(v_\pm)}=\Omega_\pm\,\zeta^n\,,\qquad\chi^{(f_\pm)}=\zeta^n\,,\\
\omega^{(w_\pm)}=\big(r^2\,\Omega_\mp-2\,Y^\flat\wedge\iota_Y\Omega_\mp\big)\,\zeta^{n-2}\,,\\
\Phi_t=Y_aY_bH-\frac{r^2}{2(n+1)}\big(\delta_{ab}H+Y_a\partial_bH+Y_b\partial_aH\big)+\frac{r^4}{4n(n+1)}\,\partial_a\partial_bH\,,\qquad H=\zeta^{n-2}\,.
\end{gathered}
\end{equation}
where $Y^\flat=Y_a\,dY^a$ and $\iota_Y$ is the contraction with $Y^a$ on the first index. For $f_\pm$, $\chi$ multiplies the generator $\mathsf f_\pm$ of Section~\ref{sec:extraction}. The two-forms of Eq.~\eqref{eq:Bdef} are $B^{(v_\pm)}=\iota_Y\Omega_\pm\,\zeta^n$ and $B^{(w_\pm)}=-r^2\,\iota_Y\Omega_\mp\,\zeta^{n-2}$. All these tensors are harmonic. $\Phi_u$ is transverse, $\Phi_t$ is the harmonic projection of $Y_aY_bH$, and $K_{ac}\Phi_{cb}=e\,\Phi_{ab}$ with the values of Eq.~\eqref{eq:Keigen}. In $D_3$ we use $r^{-2n-4}\Phi_t$ for the field $t$, as in Section~\ref{sec:master}.

Let $a_n=2^{1-n}/((n+1)(n+2))$, $b_n=a_n(n+1)/(n-1)$ and $c_n=a_{n-2}(n+2)(n+3)/(4n(n+1))$. In the normalisation~\eqref{eq:normfields}, the two-point product of two representatives with polarisations at $y_1$ and $y_2$ is $\mathfrak h_I(n)$$\,\mathfrak t_I$, with
\begin{equation}
\begin{gathered}
\mathfrak h_s=6a_n\,,\quad\mathfrak h_{v_\pm}=6a_n\,,\quad\mathfrak h_{f_\pm}=a_n\,,\quad\mathfrak h_u=6b_n\,,\quad\mathfrak h_{w_\pm}=6a_{n-2}\,,\quad\mathfrak h_t=6c_n\,,
\end{gathered}
\end{equation}
and the internal kernels $\mathfrak t_s=h_{12}^{n+2}$, $\mathfrak t_{v}=h_{12}^nQ_{12}^2$, $\mathfrak t_f=h_{12}^n$, $\mathfrak t_u=h_{12}^{n-2}\mathcal H_{12}^2$, $\mathfrak t_w=h_{12}^{n-2}\tilde Q_{12}^2$, $\mathfrak t_t=h_{12}^{n-2}$. Here $h_{12}=\det y_{12}$, $Q_{12}=z_1^T\operatorname{adj}(y_{12})\,w_2$, $\tilde Q_{12}=z_2^T\operatorname{adj}(y_{12})\,w_1$ and $\mathcal H_{12}=h_{12}(U_1\cdot U_2)-(Z_1\cdot U_2)(U_1\cdot Z_2)$. The raw CFT two-point function is $N_I(p)\,\mathfrak t_I/(\det x_{12})^{\Delta_I}$, which gives Eq.~\eqref{eq:dictionary}.

\subsection{Sphere integrals at symbolic levels}
All the invariants of Section~\ref{sec:s5}, evaluated on the representatives, reduce to integrals of products of $(Z_i\cdot Y)$ with polarisation-dependent coefficients. For null vectors $Z_i$,
\begin{equation}
\avg{(Z_1\cdot Y)^{l_1}(Z_2\cdot Y)^{l_2}(Z_3\cdot Y)^{l_3}}=\frac{l_1!\,l_2!\,l_3!}{2^L(3)_L\,b_1!\,b_2!\,b_3!}\,(Z_1\cdot Z_2)^{b_3}(Z_2\cdot Z_3)^{b_1}(Z_1\cdot Z_3)^{b_2}\,,
\end{equation}
with $L=\tfrac12(l_1+l_2+l_3)$, $b_i=L-l_i$ and $(3)_L$ the Pochhammer symbol; the integral vanishes unless the $b_i$ are non-negative integers. Factors of $Y$ not of this form are removed by contracting them with the polarisations, and derivatives act on the explicit representatives. This gives the invariants as rational functions of the levels times polynomials in the polarisations.

\subsection{The intertwining relation}
The flat Berezin measure of analytic superspace is invariant, since the superdimension of a $(2|2)\times(2|2)$ matrix is zero. The kernel $\mathsf g(X-X_0)^p$ therefore defines, by analytic continuation, an intertwiner $\mathsf S_p$ from the representation of weight $-p$ to that of weight $p$, acting on one point. Applied at point 1 to the superconformal three-point function of weights $(-p,q,r)$, it gives the three-point function of weights $(p,q,r)$, which is unique, times a constant $\mathfrak c(p,q,r)$. On the conformal primaries, $\mathsf S_p$ maps the component $s$ of weight $-p$ to the component $t$ of weight $p$. The first has dimension $-p$ and is of degree $-p$ in $y$; the second has dimension $p+4$ and is of degree $p-4$ in $y$. The dimension is thus mapped as $\Delta\mapsto4-\Delta$, the shadow transform of the conformal group, and the degree as $d\mapsto-4-d$, its analogue for the internal symmetry. On a three-point structure, a shadow transform of a scalar leg of dimension $\delta$, with the other two legs of dimensions $\delta_2,\delta_3$ and a tensor of rank $J$ on one of them, multiplies the structure by~\cite{Karateev:2018oml}
\begin{equation}
\mathsf S(\delta;\delta_2,\delta_3;J)=\frac{\pi^2\,\Gamma(\delta-2)\,\Gamma\big(\tfrac12(4-\delta+\delta_2-\delta_3+J)\big)\,\Gamma\big(\tfrac12(4-\delta-\delta_2+\delta_3+J)\big)}{\Gamma(4-\delta)\,\Gamma\big(\tfrac12(\delta+\delta_2-\delta_3+J)\big)\,\Gamma\big(\tfrac12(\delta-\delta_2+\delta_3+J)\big)}\,.
\end{equation}
Let $k_{I_1I_2I_3}(p,q,r)$ be the coefficient of the standard structure in the three-point function of the components $I_1$, $I_2$, $I_3$, with $k_{sss}=1$, and let $\rho_I$ be the shift of the dimension of component $I$ relative to $s$ ($0$ for $s$, $2$ for $u$ and $f$, $4$ for $t$). Then
\begin{equation}
k_{tI_2I_3}(p,q,r)=k_{tss}(p,q,r)\,\frac{\mathsf S(-p;q+\rho_{I_2},r+\rho_{I_3};0)\,\mathsf S(p;-q+\rho_{I_2},-r+\rho_{I_3};J)}{\mathsf S(-p;q,r;0)\,\mathsf S(p;-q,-r;0)}\,k_{sI_2I_3}(-p,q,r)\,,
\end{equation}
where $J$ is the internal rank of the components $I_2$, $I_3$. The unknown constant $\mathfrak c(p,q,r)$, and the normalisation of the map from $s$ to $t$, depend on the levels but not on the components $I_2$ and $I_3$; they cancel in the ratio to $k_{tss}$ at the same levels, which is computed directly. We use this relation only when $I_2$ and $I_3$ are $s$, $t$, $f$, or a single $u$. With $k_{tss}$ and $k_{stt}$ from direct extractions, and the reflection $p_1\to-p_1$, it gives $ttt$; applied to the direct extraction of $stu$ followed by a permutation of the legs, it gives $ttu$. It reproduces exactly the direct extractions of $stt$, $tf\bar f$ and, for internal rank two, $stu$.

\subsection{Sign conventions}
The two-point functions fix each representative only up to a sign, for a real tower, or a phase, for a complex pair. On the CFT side these choices enter through the identification~\eqref{eq:dictionary}; on the gravity side the field is the representative itself. Under a change of these choices that keeps the couplings real, the coupling of three towers $I_1$, $I_2$, $I_3$ changes by a sign $\epsilon_{I_1}\epsilon_{I_2}\epsilon_{I_3}$.

Since $v$ and $w$ enter only through $v\bar v$, $w\bar w$, $v\bar w$, $vv\bar f$, $ww\bar f$ and $vw\bar f$, the independent signs are $\epsilon_s$, $\epsilon_t$, $\epsilon_u$, $\epsilon_f$ and $\epsilon_v\epsilon_w$. Five of the 25 signs are therefore conventions, for instance those of $sss$, $sst$, $ssu$, $sv\bar w$ and $vv\bar f$; the other 20 are fixed by them.

Two conventions were fixed with the gravity side: the sign of $s$ by $sss$, and the sign of $t$ by $sst$, since the raw extraction gives $-\beta_3(\beta_3-1)J$; we therefore identify $\Phi_t$ with $-\mathscr D_t\mathbb O_p$ in Eq.~\eqref{eq:dictionary}, once for all channels and all levels. The other three follow from the choices made above, before any comparison and independent of the levels: each projector has leading coefficient $+1$, and the representatives are those listed there. With them the signs of $ssu$, $sv\bar w$ and $vv\bar f$ also agree with ours, but this is not a test.

\subsection{A numerical test}
This test does not use the analytic reconstruction and does not depend on the sign conventions. For each channel we computed the sum $R$ of the squares of the normalised three-point coefficients over orthonormal bases of the three representations, which does not depend on the choice of bases, once from Eq.~\eqref{eq:super3pt} and once from the couplings of Section~\ref{sec:s5}, and compared the ratios $R/R_{sss}$ at the same levels. At all 48 pairs of a level triple and a channel with $n_i\le2$, the 17 non-zero ratios agree to $5\times10^{-9}$, and the others vanish on both sides. We did not extend this test beyond $n_i\le2$, so the towers $t$, $u$ and $w$ enter it only at their lowest level.

\section{Data behind the formulas}\label{app:data}
We list here, for each formula of the paper, the data used to obtain it and the tests it passed afterwards. We use the following terminology. A \emph{level triple} is a choice $(n_1,n_2,n_3)$ of levels for three given towers. A \emph{draw} is a random choice of the three states at fixed levels, obtained as in Section~\ref{sec:extraction}. A \emph{test without refit} compares a formula, with all its coefficients fixed, to couplings that were not used to obtain it. All deviations are relative, $|\lambda_{\rm formula}-\lambda|/|\lambda|$, unless stated otherwise. We say that a formula is \emph{derived} when it follows algebraically from Eq.~\eqref{eq:Gfull}, and \emph{fitted} when its coefficients were determined from data; the formulas of the neutral towers are both fitted and derived.

The data behind $G_{XX}$ and Eq.~\eqref{eq:Gfull} are given in Appendix~\ref{app:fit}, Tables~\ref{tab:valid} and~\ref{tab:dataG}.

\subsection{Neutral towers with one invariant}
The functions $g$ of the neutral channels with one invariant (Table~\ref{tab:summary}) were first fitted channel by channel, as polynomials of increasing total degree in the levels. The data of each channel are level triples with $n_i\le6$ ($n_i\le4$ for $sss$, $n_i\le5$ for $ttt$), computed in order of increasing $\sigma$: they contain all triples with $J\ne0$ up to the value $\sigma_c$ of Table~\ref{tab:dataJ}, and a few triples beyond it. They also contain triples without $\SO6$ invariant ($J=0$), at which we checked that $\lambda=0$. In each channel the first degree that fits is 2. We accepted a fit only if every point is reproduced to $10^{-9}$ and if each point, removed from the data and predicted from the others, is reproduced to $10^{-9}$ (leave-one-out test, LOO). A point is left out only if the other points still determine all coefficients; this is why the number of LOO tests can be smaller than the number of triples with $J\ne0$.

The formulas were then derived for all levels (Section~\ref{sec:master}), and the derived expressions were compared again with the couplings, with no parameter, on 44 level triples with 88 draws; this includes $sss$ up to $(5,6,7)$, beyond the levels of the fit. The comparison with type IIB supergravity of Section~\ref{sec:iib} uses the data of this table for $sst$ and $ssu$.
\begin{table}[ht]
\centering\small\setlength{\tabcolsep}{4pt}
\begin{tabular}{@{}l|c|c|c|c|c|c|c@{}}
\toprule
channel & level triples & $J\ne0$ & $\sigma_c$ & beyond $\sigma_c$ & LOO tests & max.\ LOO error & after derivation\\
\midrule
$sss$ & 14 & 14 & all & 0 & 14 & $2\times10^{-12}$ & 9\\
$sst$ & 32 & 19 & 10 & 6 & 19 & $1\times10^{-10}$ & 9\\
$ssu$ & 37 & 22 & 12 & 0 & 22 & $2\times10^{-9}$ & 8\\
$stt$ & 29 & 12 & 10 & 5 & 12 & $9\times10^{-12}$ & 5\\
$stu$ & 40 & 15 & 12 & 5 & 14 & $3\times10^{-11}$ & 2\\
$ttt$ & 10 & 8 & 12 & 1 & 8 & $2\times10^{-12}$ & 7\\
$ttu$ & 25 & 9 & 16 & 0 & 8 & $4\times10^{-11}$ & 4\\
\bottomrule
\end{tabular}
\caption{Fits of the functions $g$ of the neutral channels with one invariant (Table~\ref{tab:summary}). ``Level triples'' counts all computed triples, including those without $\SO6$ invariant; the fit uses the triples with $J\ne0$: all those with $n_i\le6$ and $\sigma\le\sigma_c$, plus the number of further triples given in the fifth column. The last column is the number of level triples on which the derived formula was compared with the couplings; the largest deviation there is $6\times10^{-12}$.}\label{tab:dataJ}
\end{table}

\subsection{Neutral towers with several invariants, and the master formula}
See Table~\ref{tab:dataN}. For $uuu$, of the fifteen $\SO6$ invariants at generic levels, eleven contain no $\varepsilon$ tensor; the fit was made in the subspace spanned by $J$ and the contractions with two derivatives, which has dimension three at the six level triples $(3,4,5)$, $(3,3,4)$, $(2,4,4)$, $(4,4,6)$, $(4,5,5)$ and $(4,4,4)$ used in the fit (Section~\ref{sec:master}). The draws used in the high-level tests were made for these tests and were not used in any fit.
\begin{table}[h!]
\centering\small\setlength{\tabcolsep}{4pt}
\begin{tabular}{@{}>{\raggedright\arraybackslash}p{22mm}|>{\raggedright\arraybackslash}p{52mm}|>{\raggedright\arraybackslash}p{58mm}|l@{}}
\toprule
formula & how it was obtained & tests without refit & deviation\\
\midrule
$suu$, \eqref{eq:xuu} & Fitted on 15 level triples with $n_i\le5$ (54 draws, multiplicities 1 to 3); derived in Section~\ref{sec:master}. & $(2,5,5)$, $(4,2,4)$, $(4,3,3)$: 65 draws & $10^{-11}$\\
 & & all 71 triples of multiplicity 3 with $n_i\le10$, $\sigma\le26$; 8 draws each & $5.5\times10^{-12}$\\
\midrule
$tuu$, \eqref{eq:xuu} & Fitted on the 7 level triples of multiplicity 1 with $n_i\le4$; derived in Section~\ref{sec:master}. & $(4,3,3)$, $(4,4,4)$ (multiplicity 2) & $3\times10^{-12}$\\
 & & $(6,4,4)$ (multiplicity 3), 4 draws & $10^{-13}$\\
 & & all 40 triples of multiplicity 3 with $n_i\le10$, $\sigma\le26$; 8 draws each & $5.5\times10^{-12}$\\
\midrule
$uuu$, \eqref{eq:uuu} & Fitted: of the 15 invariants at generic levels, 11 contain no $\varepsilon$; the 36 contractions with two derivatives and $J$ span a 3-dimensional space containing $\cG$, on 6 level triples with 10 draws each (to $2\times10^{-14}$); the three coefficients, fitted at each level triple, are rational, $\tfrac12$ for $D_3$ and $S$ and $2(\sigma+4)$ for $J$, a dependence on the levels read off from these fits. Also derived in Section~\ref{sec:master}. & all 51 triples of multiplicity $\ge5$ with $n_i\le10$, $\sigma\le26$; 306 draws & $2\times10^{-10}$\\
 & & $(2,2,2)$, $(2,3,3)$, $(3,3,2)$, $(4,4,2)$ & $7\times10^{-14}$\\
\midrule
Master formula, \eqref{eq:universal} & Derived from Eq.~\eqref{eq:Gfull}; the algebraic steps were checked with computer algebra. & the formula, 19 cases in 10 channels & $3\times10^{-13}$\\
 & & each intermediate step, 44 level triples, 88 draws, 7 channels & $7\times10^{-11}$\\
\bottomrule
\end{tabular}
\caption{Channels with several invariants and the master formula. The value $2\times10^{-10}$ for $uuu$ comes from a single draw at $(6,10,10)$ where three terms of size $10^{-4}$ cancel; relative to the largest term the residual is $2\times10^{-11}$, as at the other triples. The deviations of the intermediate steps are in units of $|J|$.}\label{tab:dataN}
\end{table}

\subsection{Charged towers}
Each charged coupling of Table~\ref{tab:summary} was obtained as follows. At each level triple we computed $\lambda$ on one draw if the $\SO6$ invariant is unique, and on $m+2$ draws if there are $m>1$ invariants. We then fitted $\cG/I$, for a list of candidate invariants $I$, as a rational function of the levels. The fit uses the level triples with $n_i\le6$, and the formula is then tested without refit on level triples with largest level $7$ or $8$, which are disjoint from the former. The number of triples with a non-zero coupling is given in Table~\ref{tab:dataC}; triples where the coupling vanishes, extremal ones or those without $\SO6$ invariant, are not counted. The fit residuals are below $10^{-12}$ and the deviations on the test triples below $3\times10^{-12}$.
\begin{table}[ht]
\centering\small
\begin{tabular}{@{}l|c|c||c|c|c@{}}
\toprule
channel & fit & test & channel & fit & test\\
\midrule
$s\,v\,\bar v$ & 78 & 10 & $u\,v\,\bar w$ & 52 & 8\\
$t\,v\,\bar v$ & 42 & 7 & $v\,v\,\bar f$ & 36 & 8\\
$s\,v\,\bar w$ & 42 & 9 & $v\,w\,\bar f$ & 57 & 10\\
$t\,v\,\bar w$ & 20 & 8 & $w\,w\,\bar f$ & 27 & 8\\
$s\,w\,\bar w$ & 30 & 9 & $u\,f\,\bar f$ & 42 & 7\\
$t\,w\,\bar w$ & 42 & 10 & $s\,f\,\bar f$ & 78 & 10\\
$u\,v\,\bar v$ & 57 & 7 & $t\,f\,\bar f$ & 57 & 7\\
$u\,w\,\bar w$ & 42 & 10 & & & \\
\bottomrule
\end{tabular}
\caption{Number of level triples with a non-zero coupling used to fit the charged couplings of Table~\ref{tab:summary} ($n_i\le6$) and to test them without refit (largest level $7$ or $8$).}\label{tab:dataC}
\end{table}

The general formulas for the charged towers have a different status, summarised in Table~\ref{tab:dataU}. Eq.~\eqref{eq:chargedunified} is an algebraic rewriting of the fitted formulas. Eqs.~\eqref{eq:univhff} and~\eqref{eq:univhqq} were fitted globally, on all computed couplings of each type at once, with coefficients polynomial in the levels. Both were then tested, without refit, on control couplings with largest level 7 or 8 whose level triples were not used in the fits. Eqs.~\eqref{eq:chargedunified} and~\eqref{eq:univhff} were then tested, again without refit, at higher levels. For each of the fifteen charged channels we evaluated Eq.~\eqref{eq:Gfull} on two triples with largest level 9, two with largest level 10, and, to fix the phase conventions of our numerical harmonics, two triples with largest level 4 used in the fits. In every channel the ratio of the coupling to the formula is the same on these six triples, to $1.5\times10^{-11}$; one triple of $t\,v\,\bar w$ at level 9 vanishes on both sides. All the charged couplings of Table~\ref{tab:summary} are also reproduced at all levels by the comparison with $\mathcal N=4$ super Yang--Mills theory of Section~\ref{sec:scft}.
\begin{table}[ht]
\centering\small
\begin{tabular}{@{}>{\raggedright\arraybackslash}p{26mm}|>{\raggedright\arraybackslash}p{80mm}|>{\raggedright\arraybackslash}p{32mm}@{}}
\toprule
formula & how it was obtained & tests\\
\midrule
\eqref{eq:chargedunified} & Rewriting of the ten fitted formulas with three-forms in the variables $m$; checked with computer algebra. & those of the fitted formulas; 48 triples with largest level 9 or 10, twelve channels: $1.5\times10^{-11}$\\
\eqref{eq:univhff} & Global fit on all 119 draws of the channels $N\,f\,\bar f$ (104 level triples, $n_i\le5$); residual $2\times10^{-13}$. & 24 draws, largest level 7 or 8: $3\times10^{-13}$; 12 triples, largest level 9 or 10: $8\times10^{-13}$\\
\eqref{eq:univhqq} & Global fit on the 519 draws with non-zero coupling of the channels $N\,q\,\bar q'$ (242 level triples: 234 with $n_i\le6$, and 8 with largest level 7 that are control triples of Table~\ref{tab:dataC}; $\sigma\le18$), on 46 independent contractions; residual $4\times10^{-12}$. The coefficients are unique and rational. & the 82 other control draws, largest level 7 or 8: $7\times10^{-12}$ (70 non-zero; 12 vanish on both sides)\\
$q\,q'\,\bar f$ & The second line of Eq.~\eqref{eq:chargedunified} fits all 103 draws with non-zero coupling of the channels $q\,q'\,\bar f$ (78 level triples: 75 with $n_i\le6$, a subset of those of Table~\ref{tab:dataC}, and 3 with largest level 7) with one contraction; residual $10^{-13}$. & \\
\bottomrule
\end{tabular}
\caption{The general formulas for the charged towers.}\label{tab:dataU}
\end{table}

\subsection{Comparison with type IIB supergravity}
For $sst$ and $ssu$ we compared all the level triples of Table~\ref{tab:dataJ}: 32 for $sst$ and 37 for $ssu$. Of these, 13 for $sst$ and 15 for $ssu$ have no $\SO6$ invariant, so that both couplings vanish identically. At 15 triples for $sst$ and 9 for $ssu$ there is an invariant and $J\ne0$, but the function $g$ vanishes, and so does the coupling of~\cite{Arutyunov:1999en}. At the remaining 4 triples for $sst$ and 13 for $ssu$, the ratio $\hat\lambda/\hat g$ is $-12^{-3/2}$ to $10^{-13}$. Since few $sst$ couplings are non-zero at these levels, we also predicted $sst$ and $ssu$ at all 66 level triples with an $\SO6$ invariant and largest level $6$ or $7$. For $sst$, 12 of the 33 triples vanish in both computations, although they have an invariant, and the 21 others agree with~\cite{Arutyunov:1999en}, with the same ratio to 12 digits; for $ssu$, 6 of the 33 vanish in both and the 27 others agree in the same way.

For the couplings of~\cite{Bastianelli:1999vm} we compared 39 level triples for $sss$, 17 for $sst$, 26 for $stt$ and 14 for $ttt$. Both couplings vanish at 9, 13 and 6 of them for $sss$, $sst$ and $stt$; at all the others the ratio is $-12^{-3/2}$, to 12 digits.

\bibliographystyle{JHEP}
\bibliography{ref}

\providecommand{\href}[2]{#2}\begingroup\raggedright\begin{thebibliography}{10}

\bibitem{Freedman:1998tz}
D.~Z. Freedman, S.~D. Mathur, A.~Matusis, and L.~Rastelli, {\it {Correlation
  functions in the CFT(d) / AdS(d+1) correspondence}},  {\em Nucl. Phys. B}
  {\bf 546} (1999) 96--118, [\href{http://arxiv.org/abs/hep-th/9804058}{{\tt
  hep-th/9804058}}].

\bibitem{Lee:1998bxa}
S.~Lee, S.~Minwalla, M.~Rangamani, and N.~Seiberg, {\it {Three point functions
  of chiral operators in D = 4, N=4 SYM at large N}},  {\em Adv. Theor. Math.
  Phys.} {\bf 2} (1998) 697--718,
  [\href{http://arxiv.org/abs/hep-th/9806074}{{\tt hep-th/9806074}}].

\bibitem{Arutyunov:1999en}
G.~Arutyunov and S.~Frolov, {\it {Some cubic couplings in type IIB supergravity
  on AdS(5) x S**5 and three point functions in SYM(4) at large N}},  {\em
  Phys. Rev. D} {\bf 61} (2000) 064009,
  [\href{http://arxiv.org/abs/hep-th/9907085}{{\tt hep-th/9907085}}].

\bibitem{Bastianelli:1999vm}
F.~Bastianelli and R.~Zucchini, {\it {Three point functions for a class of
  chiral operators in maximally supersymmetric CFT at large N}},  {\em Nucl.
  Phys. B} {\bf 574} (2000) 107--129,
  [\href{http://arxiv.org/abs/hep-th/9909179}{{\tt hep-th/9909179}}].

\bibitem{Lee:1999pj}
S.~Lee, {\it {AdS(5) / CFT(4) four point functions of chiral primary operators:
  Cubic vertices}},  {\em Nucl. Phys. B} {\bf 563} (1999) 349--360,
  [\href{http://arxiv.org/abs/hep-th/9907108}{{\tt hep-th/9907108}}].

\bibitem{Arutyunov:2000py}
G.~Arutyunov and S.~Frolov, {\it {Four point functions of lowest weight CPOs in
  N=4 SYM(4) in supergravity approximation}},  {\em Phys. Rev. D} {\bf 62}
  (2000) 064016, [\href{http://arxiv.org/abs/hep-th/0002170}{{\tt
  hep-th/0002170}}].

\bibitem{Corrado:1999pi}
R.~Corrado, B.~Florea, and R.~McNees, {\it {Correlation functions of operators
  and Wilson surfaces in the d = 6, (0,2) theory in the large N limit}},  {\em
  Phys. Rev. D} {\bf 60} (1999) 085011,
  [\href{http://arxiv.org/abs/hep-th/9902153}{{\tt hep-th/9902153}}].

\bibitem{Bastianelli:1999en}
F.~Bastianelli and R.~Zucchini, {\it {Three point functions of chiral primary
  operators in d = 3, N=8 and d = 6, N=(2,0) SCFT at large N}},  {\em Phys.
  Lett. B} {\bf 467} (1999) 61--66,
  [\href{http://arxiv.org/abs/hep-th/9907047}{{\tt hep-th/9907047}}].

\bibitem{Howe:1998zi}
P.~S. Howe, E.~Sokatchev, and P.~C. West, {\it {Three point functions in N=4
  Yang-Mills}},  {\em Phys. Lett. B} {\bf 444} (1998) 341--351,
  [\href{http://arxiv.org/abs/hep-th/9808162}{{\tt hep-th/9808162}}].

\bibitem{Eden:1999gh}
B.~Eden, P.~S. Howe, and P.~C. West, {\it {Nilpotent invariants in N=4 SYM}},
  {\em Phys. Lett. B} {\bf 463} (1999) 19--26,
  [\href{http://arxiv.org/abs/hep-th/9905085}{{\tt hep-th/9905085}}].

\bibitem{Heslop:2001gp}
P.~J. Heslop and P.~S. Howe, {\it {OPEs and three-point correlators of
  protected operators in N=4 SYM}},  {\em Nucl. Phys. B} {\bf 626} (2002)
  265--286, [\href{http://arxiv.org/abs/hep-th/0107212}{{\tt hep-th/0107212}}].

\bibitem{DHoker:1998vkc}
E.~D'Hoker, D.~Z. Freedman, and W.~Skiba, {\it {Field theory tests for
  correlators in the AdS / CFT correspondence}},  {\em Phys. Rev. D} {\bf 59}
  (1999) 045008, [\href{http://arxiv.org/abs/hep-th/9807098}{{\tt
  hep-th/9807098}}].

\bibitem{Baggio:2012rr}
M.~Baggio, J.~de~Boer, and K.~Papadodimas, {\it {A non-renormalization theorem
  for chiral primary 3-point functions}},  {\em JHEP} {\bf 07} (2012) 137,
  [\href{http://arxiv.org/abs/1203.1036}{{\tt arXiv:1203.1036}}].

\bibitem{Rastelli:2016nze}
L.~Rastelli and X.~Zhou, {\it {Mellin amplitudes for $AdS_5\times S^5$}},  {\em
  Phys. Rev. Lett.} {\bf 118} (2017), no.~9 091602,
  [\href{http://arxiv.org/abs/1608.06624}{{\tt arXiv:1608.06624}}].

\bibitem{Rastelli:2017udc}
L.~Rastelli and X.~Zhou, {\it {How to Succeed at Holographic Correlators
  Without Really Trying}},  {\em JHEP} {\bf 04} (2018) 014,
  [\href{http://arxiv.org/abs/1710.05923}{{\tt arXiv:1710.05923}}].

\bibitem{Caron-Huot:2018kta}
S.~Caron-Huot and A.-K. Trinh, {\it {All tree-level correlators in
  AdS$_{5}${\texttimes}S$_{5}$ supergravity: hidden ten-dimensional conformal
  symmetry}},  {\em JHEP} {\bf 01} (2019) 196,
  [\href{http://arxiv.org/abs/1809.09173}{{\tt arXiv:1809.09173}}].

\bibitem{Hohm:2013pua}
O.~Hohm and H.~Samtleben, {\it {Exceptional Form of D=11 Supergravity}},  {\em
  Phys. Rev. Lett.} {\bf 111} (2013) 231601,
  [\href{http://arxiv.org/abs/1308.1673}{{\tt arXiv:1308.1673}}].

\bibitem{Hohm:2013vpa}
O.~Hohm and H.~Samtleben, {\it {Exceptional Field Theory I: $E_{6(6)}$
  covariant Form of M-Theory and Type IIB}},  {\em Phys. Rev. D} {\bf 89}
  (2014), no.~6 066016, [\href{http://arxiv.org/abs/1312.0614}{{\tt
  arXiv:1312.0614}}].

\bibitem{Hohm:2014qga}
O.~Hohm and H.~Samtleben, {\it {Consistent Kaluza-Klein Truncations via
  Exceptional Field Theory}},  {\em JHEP} {\bf 01} (2015) 131,
  [\href{http://arxiv.org/abs/1410.8145}{{\tt arXiv:1410.8145}}].

\bibitem{Lee:2014mla}
K.~Lee, C.~Strickland-Constable, and D.~Waldram, {\it {Spheres, generalised
  parallelisability and consistent truncations}},  {\em Fortsch. Phys.} {\bf
  65} (2017), no.~10-11 1700048, [\href{http://arxiv.org/abs/1401.3360}{{\tt
  arXiv:1401.3360}}].

\bibitem{Malek:2019eaz}
E.~Malek and H.~Samtleben, {\it {Kaluza-Klein Spectrometry for Supergravity}},
  {\em Phys. Rev. Lett.} {\bf 124} (2020), no.~10 101601,
  [\href{http://arxiv.org/abs/1911.12640}{{\tt arXiv:1911.12640}}].

\bibitem{Malek:2020yue}
E.~Malek and H.~Samtleben, {\it {Kaluza-Klein Spectrometry from Exceptional
  Field Theory}},  {\em Phys. Rev. D} {\bf 102} (2020), no.~10 106016,
  [\href{http://arxiv.org/abs/2009.03347}{{\tt arXiv:2009.03347}}].

\bibitem{Varela:2020wty}
O.~Varela, {\it {Super-Chern-Simons spectra from Exceptional Field Theory}},
  {\em JHEP} {\bf 04} (2021) 283, [\href{http://arxiv.org/abs/2010.09743}{{\tt
  arXiv:2010.09743}}].

\bibitem{Cesaro:2020soq}
M.~Ces{\`a}ro and O.~Varela, {\it {Kaluza-Klein fermion mass matrices from
  exceptional field theory and $ \mathcal{N} $ = 1 spectra}},  {\em JHEP} {\bf
  03} (2021) 138, [\href{http://arxiv.org/abs/2012.05249}{{\tt
  arXiv:2012.05249}}].

\bibitem{Duboeuf:2022mam}
B.~Duboeuf, E.~Malek, and H.~Samtleben, {\it {Kaluza-Klein spectrometry beyond
  consistent truncations: the squashed S$^{7}$}},  {\em JHEP} {\bf 04} (2023)
  062, [\href{http://arxiv.org/abs/2212.01135}{{\tt arXiv:2212.01135}}].

\bibitem{Duboeuf:2023dmq}
B.~Duboeuf, M.~Galli, E.~Malek, and H.~Samtleben, {\it {Holographic RG flow
  from the squashed to the round S7}},  {\em Phys. Rev. D} {\bf 108} (2023),
  no.~8 086002, [\href{http://arxiv.org/abs/2306.11789}{{\tt
  arXiv:2306.11789}}].

\bibitem{Duboeuf:2024tbd}
B.~Duboeuf, M.~Galli, E.~Malek, and H.~Samtleben, {\it {Consistent truncations
  and G2-invariant AdS4 solutions of D=11 supergravity}},  {\em Phys. Rev. D}
  {\bf 111} (2025), no.~6 066007, [\href{http://arxiv.org/abs/2412.13300}{{\tt
  arXiv:2412.13300}}].

\bibitem{Blair:2024ofc}
C.~D.~A. Blair, M.~Pico, and O.~Varela, {\it {Infinite and finite consistent
  truncations on deformed generalised parallelisations}},  {\em JHEP} {\bf 09}
  (2024) 065, [\href{http://arxiv.org/abs/2407.01298}{{\tt arXiv:2407.01298}}].

\bibitem{Rovere:2025jks}
D.~Rovere and C.~Sterckx, {\it {How to uplift non-maximal gauged
  supergravities}},  {\em JHEP} {\bf 03} (2026) 206,
  [\href{http://arxiv.org/abs/2510.24850}{{\tt arXiv:2510.24850}}].

\bibitem{Duboeuf:2023cth}
B.~Duboeuf, E.~Malek, and H.~Samtleben, {\it {Cubic and higher-order
  supergravity couplings for AdS vacua using Exceptional Field Theory}},  {\em
  JHEP} {\bf 05} (2024) 214, [\href{http://arxiv.org/abs/2311.00742}{{\tt
  arXiv:2311.00742}}].

\bibitem{Kim:1985ez}
H.~J. Kim, L.~J. Romans, and P.~van Nieuwenhuizen, {\it {The Mass Spectrum of
  Chiral N=2 D=10 Supergravity on S**5}},  {\em Phys. Rev. D} {\bf 32} (1985)
  389.

\bibitem{jax}
J.~Bradbury, R.~Frostig, P.~Hawkins, M.~J. Johnson, C.~Leary, D.~Maclaurin,
  G.~Necula, A.~Paszke, J.~VanderPlas, S.~Wanderman-Milne, and Q.~Zhang,
  ``{JAX}: composable transformations of {P}ython+{N}um{P}y programs.''
  \url{http://github.com/google/jax}, 2018.

\bibitem{Gunaydin:1985cu}
M.~Gunaydin, L.~J. Romans, and N.~P. Warner, {\it {Compact and Noncompact
  Gauged Supergravity Theories in Five-Dimensions}},  {\em Nucl. Phys. B} {\bf
  272} (1986) 598--646.

\bibitem{Khavaev:1998fb}
A.~Khavaev, K.~Pilch, and N.~P. Warner, {\it {New vacua of gauged N=8
  supergravity in five-dimensions}},  {\em Phys. Lett. B} {\bf 487} (2000)
  14--21, [\href{http://arxiv.org/abs/hep-th/9812035}{{\tt hep-th/9812035}}].

\bibitem{Pilch:2000ej}
K.~Pilch and N.~P. Warner, {\it {A New supersymmetric compactification of
  chiral IIB supergravity}},  {\em Phys. Lett. B} {\bf 487} (2000) 22--29,
  [\href{http://arxiv.org/abs/hep-th/0002192}{{\tt hep-th/0002192}}].

\bibitem{DHoker:1999jke}
E.~D'Hoker, D.~Z. Freedman, S.~D. Mathur, A.~Matusis, and L.~Rastelli, {\it
  {Extremal correlators in the AdS / CFT correspondence}},
  \href{http://arxiv.org/abs/hep-th/9908160}{{\tt hep-th/9908160}}.

\bibitem{DHoker:2000xhf}
E.~D'Hoker, J.~Erdmenger, D.~Z. Freedman, and M.~Perez-Victoria, {\it {Near
  extremal correlators and vanishing supergravity couplings in AdS / CFT}},
  {\em Nucl. Phys. B} {\bf 589} (2000) 3--37,
  [\href{http://arxiv.org/abs/hep-th/0003218}{{\tt hep-th/0003218}}].

\bibitem{Eden:2001wg}
B.~Eden and E.~Sokatchev, {\it {On the OPE of 1/2 BPS short operators in N=4
  SCFT(4)}},  {\em Nucl. Phys. B} {\bf 618} (2001) 259--276,
  [\href{http://arxiv.org/abs/hep-th/0106249}{{\tt hep-th/0106249}}].

\bibitem{Dolan:2001tt}
F.~A. Dolan and H.~Osborn, {\it {Superconformal symmetry, correlation functions
  and the operator product expansion}},  {\em Nucl. Phys. B} {\bf 629} (2002)
  3--73, [\href{http://arxiv.org/abs/hep-th/0112251}{{\tt hep-th/0112251}}].

\bibitem{10.7717/peerj-cs.103}
A.~Meurer, C.~P. Smith, M.~Paprocki, O.~\v{C}ert\'{i}k, S.~B. Kirpichev,
  M.~Rocklin, A.~Kumar, S.~Ivanov, J.~K. Moore, S.~Singh, T.~Rathnayake,
  S.~Vig, B.~E. Granger, R.~P. Muller, F.~Bonazzi, H.~Gupta, S.~Vats,
  F.~Johansson, F.~Pedregosa, M.~J. Curry, A.~R. Terrel, v.~Rou\v{c}ka,
  A.~Saboo, I.~Fernando, S.~Kulal, R.~Cimrman, and A.~Scopatz, {\it Sympy:
  symbolic computing in python},  {\em PeerJ Computer Science} {\bf 3} (Jan.,
  2017) e103.

\bibitem{Skenderis:2006uy}
K.~Skenderis and M.~Taylor, {\it {Kaluza-Klein holography}},  {\em JHEP} {\bf
  05} (2006) 057, [\href{http://arxiv.org/abs/hep-th/0603016}{{\tt
  hep-th/0603016}}].

\bibitem{Karateev:2018oml}
D.~Karateev, P.~Kravchuk, and D.~Simmons-Duffin, {\it {Harmonic Analysis and
  Mean Field Theory}},  {\em JHEP} {\bf 10} (2019) 217,
  [\href{http://arxiv.org/abs/1809.05111}{{\tt arXiv:1809.05111}}].

\end{thebibliography}\endgroup

\end{document}